\documentclass[12pt]{article}

\usepackage{jheppub}
\makeatletter
\def\@fpheader{\relax}
\makeatother

\usepackage{amsthm}
\usepackage{amsthm,amsmath,amssymb,mathtools}
\usepackage{mathrsfs}
\usepackage{bm}
\usepackage{booktabs}
\usepackage{braket}
\usepackage{hyperref}
\usepackage{bbm}
\usepackage{graphicx}
\usepackage{makecell}
\usepackage{placeins}
\usepackage{float}
\usepackage{caption}
\usepackage{subcaption}
\usepackage[most]{tcolorbox}
\usepackage[mathscr]{euscript}
\usepackage{dsfont}
\usepackage[mathscr]{euscript}
\usepackage{mathrsfs}
\usepackage{hyperref}
\usepackage{tikz}
\theoremstyle{definition}

\theoremstyle{remark}

\def\dalpha{\dot{\alpha}}
\def\dbeta{\dot{\beta}}

\def\mL{\mathcal{L}}

\def\dalpha{\dot{\alpha}}
\def\dbeta{\dot{\beta}}

\def\mba{\mathbf{a}}
\def\mbb{\mathbf{b}}
\def\mbc{\mathbf{c}}

\def\bea{\begin{eqnarray}}
\def\eea{\end{eqnarray}}

\newenvironment{nohyphens}{%
	\hyphenpenalty=10000
	\exhyphenpenalty=10000
	\sloppy %
}{\par}

\title{Spin Matrix theory in SU$(1,1)$ subsectors and the chiral algebra}

\author[a]{Siyi Chen}
\author[a]{\!\!, Yang Lei}
\author[b]{\!\!, Qi Wang}

\affiliation[\,a]{Institute for Quantum Science, School of Physical Science and Technology,  \\ Soochow University, No.1 Shizi Street, Suzhou 215006, P.R.~China}

\affiliation[\,b]{School of Artificial Intelligence, Sichuan Tourism University\\
 No.459 Hongling Road, Longquanyi District, Chengdu 610100, P.R.~China}

\emailAdd{siyic818@gmail.com}
\emailAdd{leiyang@suda.edu.cn}
\emailAdd{wqever.phy@gmail.com}

\abstract{\begin{nohyphens}
We investigate the relation between Spin Matrix theory (SMT) and the chiral algebra of $\mathcal{N}=4$ super Yang-Mills theory in the PSU$(1,1|2)$ subsector.
We construct an explicit realisation of the Virasoro algebra in terms of the elementary matrix oscillators of SMT, extending its global SU$(1,1)$ symmetry to an infinite dimensional algebra with central charge $c=-3(N^2-1)$.
Although the full Virasoro algebra is not a symmetry of the interacting Hamiltonian, we show that all single Virasoro descendants of the vacuum are protected.
We further analyse the four letter singlet sector at  level $4$ and obtain four independent ground states at finite $N$ for $N\ge 4$.
Their structure can be understood in terms of descendants of a protected Virasoro primary and quasiprimary composites.
In particular, we demonstrate how a planar state selected by the Virasoro algebra can be completed into an exact ground state through a single trace correction of order $1/N$.
This correction is independently reproduced using representation theoretic methods in the operator picture.
Our results suggest that the Virasoro algebra can serve as a toolkit for constructing subset of the protected spectrum of SMT.
	\end{nohyphens}
}

\date{}

\begin{document} 

	\maketitle
	
\section{Introduction}\label{sec:intro}

The $\mathcal{N}=4$ super Yang-Mills (SYM) theory with gauge group $\mathrm{SU}(N)$ is one of the most extensively studied quantum field theories in high energy physics. 
Its large amount of supersymmetry and conformal symmetry allows for analytic investigations of a wide range of physical observables. 
At the same time, the theory exhibits rich physical structures, including integrability in the planar limit \cite{Beisert:2010jr} and a gravitational dual through the AdS/CFT correspondence \cite{Maldacena:1997re,Gubser:1998bc,Witten:1998qj}. 
Despite these properties, a complete understanding of the theory remains challenging. 
One approach to simplifying the problem is to restrict attention to particular subsectors \cite{Beisert:2003jj,Beisert:2004ry} and study their dynamics in appropriate limits of the coupling.

Beyond the planar limit, representation theoretic methods have been developed to construct gauge invariant operators and compute their correlation functions at finite $N$ \cite{Brown:2007xh, Brown:2008ij,Bhattacharyya:2008rb}.
These methods have also been applied to the construction of BPS operators at weak coupling and the determination of their finite $N$ corrections \cite{Brown:2010pb, Pasukonis:2010rv,Lewis-Brown:2020nmg}.
Integrable structures have been uncovered for particular classes of operators with bare dimensions of order $N$ \cite{Carlson:2011hy, deMelloKoch:2011vn,deMelloKoch:2012sie,Bargheer:2017nne}.
More recently, the algebraic structure underlying the spectrum of the one-loop dilatation operator at finite $N$ has been investigated in \cite{Padellaro:2026ibp}.
These developments motivate the exploration of algebraic and symmetry structures that may facilitate the study of the nonplanar spectrum of $\mathcal{N}=4$ SYM.

There are fourteen decoupling limits of $\mathcal{N}=4$ SYM on $\mathbb{R}\times S^3$ \cite{Harmark:2007px}, with the resulting subsectors characterised by their respective spin groups, which are subgroups of the superconformal group $\mathrm{PSU}(2,2|4)$. 
The Cartan generators include angular momenta denoted by $\mathbf{S}_{1,2}$ and R-charges by $\mathbf{Q}_{1,2,3}$. 
The subsectors can be obtained by approaching particular BPS bounds of the form $E\geq J$, where
\begin{equation}
	J\equiv n_1 \mathbf{S}_1+n_2 \mathbf{S}_2+n_3 \mathbf{Q}_1+n_4 \mathbf{Q}_2+n_5 \mathbf{Q}_3 \,.
\end{equation}
The decoupling limit is defined by
\begin{equation}
\lambda\to 0 \,, \qquad \frac{E-J}{\lambda}=\text{fixed}\, , \qquad
N=\text{fixed} \,,
\end{equation}
where $\lambda$ is the 't Hooft coupling. 
The corresponding rescaled inverse temperature $\tilde{\beta} \equiv \beta\lambda$ is also kept fixed.
The resulting theories are described by Spin Matrix theory (SMT) \cite{Harmark:2014mpa}.
The twelve interacting cases can be classified into three families according to their spin groups:  the compact, SU$(1,1)$ and SU$(1,2)$ types.
The Hamiltonians of all these theories have been systematically constructed in \cite{Harmark:2019zkn,Baiguera:2020jgy, Baiguera:2020mgk, Baiguera:2021hky, Baiguera:2022pll}. 
See also \cite{Baiguera:2023fus} for a review on this topic.

On the string theory side, the SMT limits of the AdS/CFT correspondence lead to non-relativistic strings propagating in $U(1)$-Galilean geometries
\cite{Harmark:2017rpg,Harmark:2018cdl}.
The corresponding string backgrounds and their relation to Penrose limits of AdS$_5\times S^5$ were subsequently investigated in \cite{Harmark:2020vll}.

Despite this progress, the field theory formulation of SMT in terms of semi-local fields remains less understood.
In particular, it is still unclear how to formulate the SU$(1,2)$ type SMTs as effective quantum field theories in terms of such fields.
Recent developments towards constructing field theories with SU$(1,2)$ symmetry and understanding their holographic descriptions can be found in \cite{Lambert:2021nol,Baiguera:2024vlj,Lei:2025zal}.
For the SU$(1,1)$ type SMTs, on the other hand, semi-local field descriptions have been developed \cite{Baiguera:2020jgy,Auzzi:2026gan}.
The largest subsector of this type is characterised by the spin group PSU$(1,1|2)$, whose SMT Hamiltonian was constructed in \cite{Baiguera:2021hky,Baiguera:2022pll}, building on earlier studies \cite{Bellucci:2006bv,Beisert:2007sk,Zwiebel:2005er}.
The emergence of a two dimensional conformal field theory describing low energy excitations around Fermi surface states in this subsector was previously investigated in \cite{Berkooz:2014uwa}.
An interesting feature of the field formulation of this class of SMTs is that the effective fields exhibit transformation properties similar to those of ghost fields in two dimensional conformal field theories.

An independent development in the study of protected sectors of $\mathcal{N}=4$ SYM is the chiral algebra construction \cite{Gadde:2011uv,Beem:2013sza,Bonetti:2016nma}.
The associated two dimensional chiral algebra contains the small $\mathcal{N}=4$ superconformal algebra, whose global subalgebra is precisely psu$(1,1|2)$.
Recent developments concerning the algebraic structure of the chiral algebra and its relation to extended $\mathcal{W}$-algebras can be found in \cite{Gaberdiel:2025eaf,Bonetti:2025kan}.
In the chiral algebra construction, the Schur letters of the hypermultiplet and vector multiplet are represented by symplectic bosons and fermionic ghost fields, respectively.
The chiral algebra, however, describes a protected sector consisting of operators satisfying the Schur shortening conditions, whereas SMT also contains states with non-zero anomalous dimensions due to the interactions between BPS letters.
Nevertheless, the similarity between the transformation properties of the effective ghost like fields in SMT and those appearing in the chiral algebra construction suggests that certain aspects of the chiral algebra structure may persist in the near-BPS theory.

There are three distinct $\frac{1}{8}$-BPS subsectors of $\mathcal{N}=4$ SYM, characterised by the spin groups SU$(2|3)$, SU$(1,2|2)$ and PSU$(1,1|2)$.
The BPS spectra of the former two subsectors were studied in \cite{Kinney:2005ej,Grant:2008sk}, respectively, while the PSU$(1,1|2)$ subsector raises the question of whether supersymmetric black holes can exist in this sector.
The analysis of the Macdonald limit of the superconformal index in \cite{Choi:2018hmj} suggested the possible existence of gravitational configurations with an entropy of order $N^2$.
However, subsequent studies have questioned the validity of the corresponding saddle point and found no evidence for fortuitous operators in this subsector within the range of charges explored \cite{Chang:2013fba, Chang:2022mjp,Chang:2023ywj}.
Understanding the structure of the protected spectrum and the distinction between monotone and fortuitous operators is therefore of interest from the perspective of black hole microstates \cite{Chang:2024zqi}.

Previous investigations of these questions have primarily been carried out in the operator picture, using cohomological methods and chiral algebra techniques.
Spin Matrix theory provides a complementary Hamiltonian formulation in which both protected ground states and excitations above the BPS bound can be studied directly in the state picture.
The conformal mapping between the state and operator pictures developed in \cite{Baiguera:2024vlj} motivates us to investigate how the algebraic structure of the chiral algebra is realised in the Hilbert space of SMT.
Of particular interest is whether this structure admits a realisation in terms of the elementary letters of SMT, allowing us to explore its relation to the interacting Hamiltonian beyond the protected sector.

In this paper, we investigate these questions in the PSU$(1,1|2)$ SMT.
In the Section \ref{sec:letters}, we first review the oscillator realisation of the global symmetry algebra and establish the correspondence between the elementary letters of SMT and the fields in the chiral algebra construction.
We then construct an explicit realisation of the Virasoro generators in the state picture and study the transformation properties of the interacting Hamiltonian under these generators.
In Section \ref{sec:groundstates}, we then examine the ground states of the Hamiltonian at finite $N$ and investigate their correspondence with operators in the chiral algebra.
Although our explicit analysis of the spectrum is restricted to protected states, the Hamiltonian formulation developed here may provide a starting point for investigating the organisation of near-BPS excited states.
We conclude in Section \ref{sec:conclusion} with future directions.

\section{Letters and algebra in PSU$(1,1|2)$}
\label{sec:letters}

In this section, we introduce the letters of the PSU$(1,1|2)$ SMT and their transformation properties under the global symmetry algebra. 
We will first review the oscillator representation of the letters and subsequently construct the symmetry generators in terms of the matrix oscillators of SMT.

\subsection{The letters and global symmetry}\label{ssec:letters-symmetry}

The decoupling condition for the PSU$(1,1|2)$ subsector of $\mathcal{N}=4$ SYM is given by \cite{Baiguera:2021hky,Baiguera:2022pll}
\begin{equation}\label{eq:decoupling-schur}
	E_0 = \mathbf{S}_1 + \mathbf{Q}_1 + \mathbf{Q}_2 \,,
\end{equation}
where $E_0$ denotes the bare energy.
Following the oscillator representation of $\mathcal{N}=4$ SYM in \cite{Harmark:2007px,Baiguera:2021hky,Baiguera:2022pll}, we introduce two sets of bosonic oscillators $\mba^\alpha$ and $\mbb^{\dalpha}$, with $\alpha,\dot{\alpha}\in{1,2}$, and one set of fermionic oscillators $\mbc^a$, with $a\in{1,2,3,4}$, satisfying
\begin{equation}\label{eq:oscillator-commu}
	[\mba^\alpha,\mba_\beta^\dagger] = \delta_\beta^{\alpha}, \quad
	[\mbb^{\dalpha},\mbb_{\dbeta}^\dagger] = \delta_{\dbeta}^{\dalpha}, \quad
	\{\mbc^a,\mbc_b^\dagger\} = \delta_b^a \,,
\end{equation}
with all other graded commutators vanishing.

In the oscillator representation, the decoupling condition \eqref{eq:decoupling-schur} restricts the occupation numbers to
\begin{equation}
N_{\mba_2}=N_{\mbb_2}=N_{\mbc_1}=0\,, \qquad N_{\mbc_4}=1\,.
\end{equation}
Together with the central charge constraint of the oscillator representation,
\begin{equation}
	N_{\mba_1}-N_{\mbb_1}+N_{\mbc_2}+N_{\mbc_3}=1\,,
\end{equation}
this determines the letters that survive the decoupling limit. 
They consist of two complex scalars $\Phi^{1,2}$ and two fermions $\psi^{1,2}$, together with their descendants generated by the derivative operator $\mba_1^\dagger\mbb_1^\dagger$. 
Their normalised oscillator representations are
\begin{eqnarray}\label{eq:ocsillator-to-letter}
\ket{\Phi_n^1} &=& \frac{1}{n!}(\mba_1^\dagger\mbb_1^\dagger)^n
\mbc_3^\dagger\mbc_4^\dagger\ket{0}\,, \qquad 
\ket{\Phi_n^2} = \frac{1}{n!}(\mba_1^\dagger\mbb_1^\dagger)^n
\mbc_2^\dagger\mbc_4^\dagger\ket{0}\,,\\ \nonumber
\ket{\psi_n^1} &=& \frac{1}{\sqrt{n!(n+1)!}}(\mba_1^\dagger\mbb_1^\dagger)^n
\mba_1^\dagger\mbc_4^\dagger\ket{0}\,, \quad 
\ket{\psi_n^2} =-\frac{1}{\sqrt{n!(n+1)!}}(\mba_1^\dagger\mbb_1^\dagger)^n
\mbb_1^\dagger\mbc_2^\dagger\mbc_3^\dagger \mbc_4^\dagger\ket{0}\,,
\end{eqnarray}
where $n\geq 0$ denotes the number of derivatives.

It is worth noting that the two fermions originate from different representations of the parent theory \cite{Baiguera:2022pll}. 
In the larger PSU$(1,2|3)$ subsector, $\psi^1$ descends from the chiral fermionic singlet, whereas $\psi^2$ belongs to the triplet of anti-chiral fermions. Upon restriction to the PSU$(1,1|2)$ subsector, the two fermions form a doublet under an emergent SU$(2)_A$ automorphism symmetry \cite{Baiguera:2021hky,Beisert:2007sk}. The two scalars, on the other hand, transform as a doublet under the SU$(2)_R$ R-symmetry.

We now introduce the generators of the psu$(1,1|2)$ algebra in the oscillator representation. 
Notations are consistent with \cite{Baiguera:2021hky}.
Its bosonic subalgebra consists of the conformal algebra $\mathfrak{su}(1,1)$ and the R-symmetry algebra su$(2)_R$, whose generators are given by
\begin{align}
	\begin{split}
\mathrm{SU}(1,1): &\qquad
L_+ = \mba_1^\dagger\mbb_1^\dagger\,,\quad
L_0 = \frac{1}{2}(1+\mba_1^\dagger\mba_1+\mbb_1^\dagger\mbb_1)\,,\quad
L_- = \mba_1\mbb_1\,,\\
\mathrm{SU}(2)_R: &\qquad
R_+ = \mbc_3^\dagger\mbc_2,,\quad R_- = \mbc_2^\dagger\mbc_3\,,\quad
R_0 = \frac{1}{2}(\mbc_3^\dagger\mbc_3-\mbc_2^\dagger\mbc_2)\,.
	\end{split}
\end{align}
They satisfy the commutation relations
\begin{align}
	\begin{split}
[L_0,L_\pm]&=\pm L_\pm,,\qquad [L_+,L_-]=-2L_0\,,\\
[R_0,R_\pm]&=\pm R_\pm\,,\qquad [R_+,R_-]=2R_0\,.
	\end{split}
\end{align}

Having determined the action of the global symmetry generators on individual letters, we now lift these generators to the Hilbert space of SMT in terms of its matrix creation and annihilation operators. 
The SU$(2)_R$ generators are given by
\begin{align}
R_0 = \frac{1}{2} \sum_{n=0}^\infty  \text{tr} \left(
\Phi_n^{1\dagger} \Phi_n^1 -  \Phi_n^{2\dagger} \Phi_n^2
\right), \quad R_+ = R_-^\dagger = \sum_{n=0}^\infty  \, \text{tr} (\Phi_n^{1\dagger} \Phi_n^2) \,.
\end{align}
The corresponding SU$(1,1)$ generators are given by
\begin{align}\label{eq:SU112-modes}
	\begin{split}
L_+ &= \sum_{n=0}^\infty \sum_{a=1}^2 (n+1) \, \text{tr} (\Phi_{n+1}^{a\dagger} \Phi_n^a) + \sum_{n=0}^\infty \sum_{a=1}^2  \sqrt{(n+1)(n+2)} \, \text{tr} (\psi_{n+1}^{a \dagger} \psi_n^a) \\
L_0 &= \sum_{n=0}^\infty \sum_{a=1}^2 \left(n+\frac{1}{2}\right) \, \text{tr} (\Phi_{n}^{a\dagger} \Phi_n^a)  + \sum_{n=0}^\infty \sum_{a=1}^2  (n+1) \, \text{tr} (\psi_n^{a\dagger} \psi_n^a) \\
L_{-} &= \sum_{n=0}^\infty \sum_{a=1}^2 (n+1) \, \text{tr} (\Phi_{n}^{a\dagger} \Phi_{n+1}^a) + \sum_{n=0}^\infty \sum_{a=1}^2  \sqrt{(n+1)(n+2)} \, \text{tr} (\psi_{n}^{a \dagger} \psi_{n+1}^a) \,.
	\end{split}
\end{align}
In anticipation of the infinite dimensional extension of the global conformal algebra, we adopt the standard Virasoro mode convention by identifying
\begin{equation}
L_+ = \mathcal{L}_{-1}, \qquad L_0 = \mathcal{L}_0, \qquad L_- = \mathcal{L}_1 
\end{equation}
such that the SU$(1,1)$ commutation relations can then be written as
\begin{equation}
	[\mL_m,\mL_n] = (m-n) \mL_{m+n} \,.
\end{equation}
The lowest weight representations of SU$(1,1)$ labelled by the spin $j$ are given by \cite{Baiguera:2020jgy}
\begin{align}\label{eq:SU11-representation}
	\begin{split}
		\mathcal{L}_{-1}\ket{j,n}
		&=\sqrt{(n+1)(n+2j)}\ket{j,n+1}\,,\\
		\mathcal{L}_{1}\ket{j,n}
		&=\sqrt{n(n+2j-1)}\ket{j,n-1}\,,\\
		\mathcal{L}_0\ket{j,n}
		&=(j+n)\ket{j,n}\,,
	\end{split}
\end{align}
where $n\geq0$ labels the descendants of the lowest weight state $\ket{j,0}$.
Comparing with \eqref{eq:SU112-modes}, we find that the scalar and fermionic letters transform in the $j=\frac{1}{2}$ and $j=1$ representations of SU$(1,1)$, respectively.

Unlike the SU$(2)_R$ symmetry, the SU$(2)_A$ automorphism is not manifest in the original oscillator representation of $\mathcal{N}=4$ SYM, but admits a simple realisation in terms of the matrix oscillators of SMT:
\begin{equation}
\mathfrak{R}_0 = \frac{1}{2} \sum_{k=0}^\infty \text{tr}(\psi_k^{1\dagger}\psi_k^1 - \psi_k^{2\dagger}\psi_k^2), \quad \mathfrak{R}_+ = \sum_{k=0}^\infty \text{tr}(\psi_k^{1\dagger} \psi_k^2), \quad \mathfrak{R}_- =\sum_{k=0}^\infty \text{tr}(\psi_k^{2\dagger} \psi_k^1)  \,.
\end{equation}

For the fermionic generators, we adopt the conventions of \cite{Baiguera:2022pll}. The eight supercharges preserving the decoupling condition \eqref{eq:decoupling-schur} are
\begin{equation}
Q_a = \mba_1\mbc_a^\dagger,,\qquad S_a = \mbb_1\mbc_a\,,\qquad a\in{2,3}\,,
\end{equation}
together with their Hermitian conjugates $Q_a^\dagger$ and $S_a^\dagger$.
Acting with these generators on the normalised letter states, we obtain the following realisation of the supercharges in terms of the matrix creation and annihilation operators of SMT:
\begin{align}\label{eq:letter-supercharge}
	\begin{split}
Q_3^\dagger &= \sum_{n=0}^\infty \sqrt{n+1} \, \text{tr} (\psi^{1\dagger}_n \Phi_n^1) + \sum_{n=0}^\infty	 \sqrt{n+1} \, \text{tr} (\Phi^{2\dagger}_{n+1} \psi_n^2) \,, \\
Q_2^\dagger &= \sum_{n=0}^\infty \sqrt{n+1} \, \text{tr} (\psi^{1\dagger}_n \Phi_n^2) - \sum_{n=0}^\infty	 \sqrt{n+1} \, \text{tr} (\Phi^{1\dagger}_{n+1} \psi_n^2) \,, \\
S_3^\dagger &= \sum_{n=0}^\infty \sqrt{n+1} \, \text{tr} (\psi^{1}_n \Phi_{n+1}^{1\dagger})+ \sum_{n=0}^\infty	 \sqrt{n+1} \, \text{tr} (\Phi^{2}_{n} \psi_n^{2\dagger}) \,, \\ 
S_2^\dagger &= -\sum_{n=0}^\infty \sqrt{n+1} \, \text{tr} (\psi^{2\dagger}_n \Phi_{n}^{1}) + \sum_{n=0}^\infty	 \sqrt{n+1} \, \text{tr} (\Phi^{2\dagger}_{n+1} \psi_n^1) \,.
	\end{split}
\end{align}
The generators constructed above provide an explicit realisation of the global symmetry algebra on the Hilbert space of SMT. 
In the following subsection, we use the transformation properties of the SMT letters under these generators to establish their correspondence with the fields appearing in the chiral algebra construction.

\subsection{Maps between SMT letters and the chiral algebra notation}
\label{ssec:SMTtochiral}

Having established the oscillator realisation of the PSU$(1,1|2)$ algebra in SMT, we now examine the correspondence between the elementary letters in the state picture and the fields appearing in the chiral algebra construction \cite{Beem:2013sza}.
To establish this connection, we consider the embedding of the $\mathcal{N}=2$ superconformal algebra into the parent $\mathcal{N}=4$ superconformal algebra and identify the generators relevant to the cohomological construction in terms of the oscillators introduced in \eqref{eq:oscillator-commu}.

Let us first review the algebraic structure underlying the chiral algebra construction in four dimensional $\mathcal{N}=2$ superconformal field theories.
Upon selecting a two dimensional plane parametrised by the complex coordinates $(z,\bar{z})$, the construction requires a nilpotent supercharge $\mathtt{Q}$ and a conformal subalgebra satisfying the following conditions \cite{Beem:2013sza}:
\begin{itemize}
	\item The supercharge $\mathtt{Q}$ is nilpotent,
\begin{equation}\label{eq:nilponent-condition}
		\mathtt{Q}^2=0\,.
\end{equation}
	\item The conformal subalgebra consists of a holomorphic part generated by $\mathcal{L}_{0,\pm1}$ and a twisted antiholomorphic part generated by $\hat{\mathcal{L}}_{0,\pm1}$. 
	The latter is obtained by combining the anti-holomorphic conformal generators $\bar{\mathcal{L}}_{0,\pm1}$ with the SU$(2)_{\mathcal{R}}$ R-symmetry generators.
	\item The holomorphic conformal generators are $\mathtt{Q}$-closed,
	\begin{equation}
[\mathtt{Q},\mathcal{L}_n]=0\,, \qquad n=0,\pm1\,.
	\end{equation}
	\item The twisted antiholomorphic conformal generators are $\mathtt{Q}$-exact, namely
	\begin{equation}
\hat{\mathcal{L}}_n=\{\mathtt{Q},\mathcal{G}_n\}\,, \qquad n=0,\pm1\,,
	\end{equation}
for some fermionic generators $\mathcal{G}_n$.
\end{itemize}
As a consequence, the holomorphic conformal algebra acts on the $\mathtt{Q}$-cohomology, while the twisted antiholomorphic conformal algebra acts trivially.
Our aim is to identify the oscillator counterparts of these generators in the conventions of SMT and verify the above relations explicitly. This will allow us to establish the connection between the Schur shortening conditions and the SMT decoupling condition at the level of elementary letters.

We first specify the SU$(2)_{\mathcal{R}}\times$ U$(1)_r$ R-symmetry of the $\mathcal{N}=2$ superconformal algebra. 
Note that SU$(2)_{\mathcal{R}}$ is distinct from the SU$(2)_R$ symmetry of SMT introduced in the previous subsection. 
The generators of SU$(2)_{\mathcal{R}}$ are
\begin{equation}
	\mathcal{R}_0 = \frac{1}{2}(\mbc_4^\dagger\mbc_4-\mbc_1^\dagger\mbc_1)\,,\qquad
	\mathcal{R}_+ = -\mbc_4^\dagger\mbc_1\,,\qquad
	\mathcal{R}_- = -\mbc_1^\dagger\mbc_4\,.
\end{equation}
The signs of $\mathcal{R}_\pm$ are chosen to match the conventions of \cite{Beem:2013sza}. The U$(1)_r$ generator is given by
\begin{equation}
	r = \frac{1}{2}
	\left(\mbc_2^\dagger\mbc_2+\mbc_3^\dagger\mbc_3
	-\mbc_1^\dagger\mbc_1-\mbc_4^\dagger\mbc_4\right)\,.
\end{equation}
While the holomorphic conformal generators $\mathcal{L}_{0,\pm1}$ have already been identified in the previous subsection, the antiholomorphic conformal generators are realised in terms of the oscillators with index $2$:
\begin{equation}
	\bar{\mathcal{L}}_{-1}=\mba_2^\dagger\mbb_2^\dagger\,,\qquad
	\bar{\mathcal{L}}_0=\frac{1}{2}
	\left(1+\mba_2^\dagger\mba_2+\mbb_2^\dagger\mbb_2\right)\,,\qquad
	\bar{\mathcal{L}}_1=\mba_2\mbb_2\,.
\end{equation}

The dictionary between the supercharges relevant to the chiral algebra construction and their oscillator realisation is summarised in Table \ref{table:map-betweenletters}.
\begin{table}
	\setlength{\tabcolsep}{24pt}
	\centering
	\begin{tabular}{cc}
		\toprule[1.5pt]  
		Generators in \cite{Beem:2013sza}		&  Oscillators in \cite{Baiguera:2022pll}  \\
		\hline
		$\mathcal{Q}_-^1$	& $\mba_2^\dagger \mbc_1$ \\ 
		\hline
		$\mathcal{Q}_-^2$	&  $\mba_2^\dagger \mbc_4$ \\
		\hline
		$\tilde{\mathcal{Q}}_{1\dot{-}}$	& $\mbb_2^\dagger \mbc_1^\dagger$ \\
		\hline
		$\tilde{\mathcal{Q}}_{2\dot{-}}$	& $\mbb_2^\dagger \mbc_4^\dagger$ \\
		\hline
		$\mathcal{S}_1^-$	& $\mbc_1^\dagger \mba_2$ \\
		\hline
		$\mathcal{S}_2^-$	& $\mbc_4^\dagger \mba_2$ \\
		\hline
		$\tilde{\mathcal{S}}^{1\dot{-}}$	& $\mbb_2 \mbc_1$ \\
		\hline
		$\tilde{\mathcal{S}}^{2\dot{-}}$	& $\mbb_2 \mbc_4$ \\
		\hline
	\end{tabular}
	\caption{Supercharges in terms of oscillators}
	\label{table:map-betweenletters}
\end{table}
Using this dictionary, the two nilpotent supercharges defining the chiral algebra cohomology in \cite{Beem:2013sza} can be written as
\begin{equation}
\mathtt{Q}_1 = \mathcal{Q}_-^1+\tilde{\mathcal{S}}^{2\dot{-}}
= \mba_2^\dagger\mbc_1+\mbb_2\mbc_4\,,\qquad 
\mathtt{Q}_2 = \mathcal{S}_1^--\tilde{\mathcal{Q}}_{2\dot{-}}
		= \mba_2\mbc_1^\dagger-\mbb_2^\dagger\mbc_4^\dagger\,.
\end{equation}
They satisfy the nilpotency condition \eqref{eq:nilponent-condition}, namely
\begin{equation}\label{eq:nilponency-Q1q2}
	\mathtt{Q}_1^2=\mathtt{Q}_2^2=0\,,
\end{equation}
which follows directly from the oscillator algebra \eqref{eq:oscillator-commu}.

The holomorphic nature of the chiral algebra can now be understood directly from the oscillator representation. Since the holomorphic conformal generators involve only the bosonic oscillators with index $1$, they commute with both nilpotent supercharges:
\begin{equation}\label{eq:holo-commu-check}
	[\mathcal{L}_m,\mathtt{Q}_\alpha]=0\,, \qquad m\in\{-1,0,1\}\,,\qquad \alpha\in\{1,2\}\,.
\end{equation}
The antiholomorphic conformal generators, on the other hand, become $\mathtt{Q}_a$-exact after twisting by the SU$(2)_{\mathcal{R}}$ R-symmetry. Indeed, using the oscillator algebra, we obtain
\begin{align}\label{eq:hat-coho-exact}
	\begin{split}
\hat{\mathcal{L}}_{-1}
&=\{\mathtt{Q}_1,\tilde{\mathcal{Q}}_{1\dot{-}}\}=\mba_2^\dagger\mbb_2^\dagger-\mbc_1^\dagger\mbc_4 =\bar{\mathcal{L}}_{-1}+\mathcal{R}_-\,,\\
\hat{\mathcal{L}}_1
&=\{\mathtt{Q}_1,\mathcal{S}_2^-\}=\mba_2\mbb_2+\mbc_4^\dagger\mbc_1
=\bar{\mathcal{L}}_1-\mathcal{R}_+\,,\\
2\hat{\mathcal{L}}_0 &=\{\mathtt{Q}_1,\mathtt{Q}_1^\dagger\}=1+\mba_2^\dagger\mba_2+\mbb_2^\dagger\mbb_2 +\mbc_1^\dagger\mbc_1-\mbc_4^\dagger\mbc_4=2(\bar{\mathcal{L}}_0-\mathcal{R}_0)\,.
	\end{split}
\end{align}
The same twisted antiholomorphic generators are exact with respect to $\mathtt{Q}_2$:
\begin{equation}
\hat{\mathcal{L}}_{-1} =-\{\mathtt{Q}_2,\mathcal{Q}_-^2 \}\,,\qquad
\hat{\mathcal{L}}_1 =\{\mathtt{Q}_2,\tilde{\mathcal{S}}^{1\dot{-}}\}\,,\qquad
2\hat{\mathcal{L}}_0 =\{\mathtt{Q}_2,\mathtt{Q}_2^\dagger\}\,.
\end{equation}
These relations reproduce the twisted antiholomorphic conformal algebra of \cite{Beem:2013sza}.
The collections of \eqref{eq:nilponency-Q1q2}-\eqref{eq:hat-coho-exact} thus establish that the oscillator realisation satisfies the algebraic requirements of the chiral algebra construction reviewed above.

We are now in a position to identify the relation between the Schur shortening conditions and the SMT decoupling condition at the level of elementary letters.
To this end, we first establish the dictionary between the Cartan generators of the $\mathcal{N}=2$ superconformal algebra and those of $\mathcal{N}=4$ SYM.
Following the oscillator conventions of \cite{Harmark:2007px}, we identify the Cartan generators of the Lorentz algebra as
\begin{equation}
j_1=\frac{1}{2}(N_{\mba_1}-N_{\mba_2}) =\frac{\mathbf{S}_1-\mathbf{S}_2}{2}\,,
	\qquad
j_2=\frac{1}{2}(N_{\mbb_1}-N_{\mbb_2}) =\frac{\mathbf{S}_1+\mathbf{S}_2}{2}\,.
\end{equation}
Similarly, the R-symmetry generators of the embedded $\mathcal{N}=2$ superconformal algebra are related to the R-charges of $\mathcal{N}=4$ SYM by
\begin{equation}
\mathcal{R}_0=\frac{\mathbf{Q}_1+\mathbf{Q}_2}{2}\,, \qquad
r=-\mathbf{Q}_3\,.
\end{equation}
The two Schur shortening conditions in \cite{Beem:2013sza} are given by
\begin{equation}\label{eq:Schur-shortening}
	\hat{\mathcal{L}}_0=\frac{1}{2}(E-j_1-j_2)-\mathcal{R}_0=0\,,
	\qquad
	\mathcal{Z}\equiv j_1-j_2+r=0\,.
\end{equation}
Using the above dictionary, the corresponding generators in the free oscillator representation can be written as
\begin{equation}\label{eq:Schur-SMT-Cartan}
	2\hat{\mathcal{L}}_0=E_0-\mathbf{S}_1-\mathbf{Q}_1-\mathbf{Q}_2\,,
	\qquad
	\mathcal{Z}=-\mathbf{S}_2-\mathbf{Q}_3\,.
\end{equation}
We thus observe that the first Schur shortening condition coincides with the SMT decoupling condition \eqref{eq:decoupling-schur}.

To examine the second condition, we compute the anticommutator between the two nilpotent supercharges,
\begin{equation}
\{\mathtt{Q}_1,\mathtt{Q}_2\} =N_{\mba_2}-N_{\mbb_2}+N_{\mbc_1}+N_{\mbc_4}-1
	=-\mathcal{Z}\,,
\end{equation}
where the last equality holds upon imposing the central charge constraint of the physical oscillator representation.
The two generators appearing in the Schur shortening conditions therefore admit the oscillator realisations
\begin{align}
	\begin{split}
2\hat{\mathcal{L}}_0 &=N_{\mba_2}+N_{\mbb_2}+N_{\mbc_1}
		+(1-N_{\mbc_4})\,,\\
\mathcal{Z}&=N_{\mbb_2}-N_{\mba_2} -N_{\mbc_1}+(1-N_{\mbc_4})\,.
	\end{split}
\end{align}
Since all four terms in the expression for $2\hat{\mathcal{L}}_0$ are non-negative, the condition $\hat{\mathcal{L}}_0=0$ implies
\begin{equation}
	N_{\mba_2}=N_{\mbb_2}=N_{\mbc_1}=0\,, \qquad N_{\mbc_4}=1\,.
\end{equation}
These are precisely the oscillator constraints imposed by the SMT decoupling condition \eqref{eq:decoupling-schur}, and they automatically imply $\mathcal{Z}=0$ \cite{Harmark:2007px}.
Together with the central charge constraint, the Schur shortening conditions thus select the same elementary letters as the PSU$(1,1|2)$ SMT.

Finally, the holomorphic conformal dimension of the corresponding Schur letters is determined by
\begin{equation}
	h=\frac{1}{2}(E_0+j_1+j_2) =\frac{1}{2}(E_0+\mathbf{S}_1)\,.
\end{equation}
In particular, the scalar and fermionic letters carry holomorphic conformal dimensions
\begin{equation}\label{eq:holomorphic-dimension}
h({\Phi_n^a})=n+\frac{1}{2},, \qquad h(\psi_n^a)=n+1\,,
\end{equation}
in agreement with the eigenvalues of $\mathcal{L}_0$ obtained from the matrix oscillator realisation \eqref{eq:SU112-modes} in the previous subsection.

The holomorphic conformal generators preserve this letter space and admit the matrix oscillator realisation given in \eqref{eq:SU112-modes}. 
The twisted antiholomorphic generators, however, act trivially on the cohomology classes. 
In particular, the action of $\hat{\mathcal{L}}_{-1}$ on a Schur letter generally produces an exact state outside the space of letters retained by the SMT decoupling limit. 
Consequently, the twisted antiholomorphic algebra does not admit a nontrivial restriction to the SMT letter space.
This establishes the connection between the holomorphic global conformal algebra in the chiral algebra construction and its realisation in the state picture of SMT. 
Motivated by the Virasoro symmetry of the chiral algebra, we next investigate whether the global conformal generators in \eqref{eq:SU112-modes} admit an infinite dimensional extension directly in terms of the matrix oscillators of SMT.

\subsection{Virasoro algebra}\label{ssec:Virasoro}

In the previous subsection, we have established the correspondence between the holomorphic global conformal algebra in the chiral algebra construction and its oscillator realisation in SMT.
In the chiral algebra, the global conformal algebra is extended to a Virasoro algebra generated by the modes of the holomorphic stress tensor \cite{Beem:2013sza}.
It is therefore natural to ask whether this extension admits an explicit realisation in terms of the matrix oscillators of SMT.
To address this question, we first review the free field realisation of the chiral algebra associated with $\mathcal{N}=4$ SYM. 
We then establish the map between these fields and the elementary letters of SMT, and use the stress tensor to construct the corresponding Virasoro generators in the state picture.

The free field realisation consists of a pair of symplectic bosons $\Phi^{1,2}(z)$ of conformal dimension $h=\frac{1}{2}$ and a pair of fermionic fields $\psi^{1,2}(z)$ of conformal dimension $h=1$, both transforming in the adjoint representation of SU$(N)$. 
The latter constitute the small algebra of the $bc$ ghost system, generated by $b$ and $\partial c$.
The two pairs of fields admit canonical stress tensors, whose sum generates the Virasoro algebra of the chiral algebra construction \cite{Beem:2013sza}. Our aim is to express the modes of this stress tensor entirely in terms of the matrix creation and annihilation operators introduced in Section \ref{ssec:letters-symmetry}.

Let us first consider the scalar sector.
Recall that the chiral fields are obtained from the cohomology classes of the twisted translated Schur operators.
Following \cite{Beem:2013sza}, we write
\begin{align}\label{eq:twisted-scalar-fields}
q(z) &=\left[ \Phi^1(z,\bar{z}) +\bar{z}\Phi^{2\dagger}(z,\bar{z})
\right]_{\mathtt{Q}}\,,\qquad \tilde{q}(z)=\left[\Phi^2(z,\bar{z})-\bar{z}\Phi^{1\dagger}(z,\bar{z})
\right]_{\mathtt{Q}}\,.
\end{align}
Here we use the same notation for the four dimensional
scalar fields and their counterparts in the chiral algebra,
distinguished by their coordinate dependence.
As a consequence of the twisted translation generated by $\hat{\mathcal{L}}_{-1}$, the OPEs of these fields are meromorphic in cohomology.
\begin{align}\label{eq:scalar-chiral-OPE}
	\begin{split}
&q(z) q(w) \sim \text{regular}, \qquad \tilde{q}(z) \tilde{q}(w) \sim \text{regular} \\
& q(z) \tilde{q}(w) \sim \frac{1}{z-w}, \qquad  \tilde{q}(z) q(w) \sim -\frac{1}{z-w}
	\end{split}
\end{align}

We now seek an oscillator realisation of these chiral fields in terms of the SMT matrix oscillators introduced in Section \ref{ssec:letters-symmetry}.
The OPEs in \eqref{eq:scalar-chiral-OPE} can be reproduced by the following mode expansions (see also \cite{Ginsparg:1988ui}):
\begin{align}\label{eq:qtildeq-modes}
	\begin{split}
q(z)&:= \sum_{k=0}^{\infty}\Phi_k^{1\dagger}z^k +\sum_{k=0}^{\infty} \Phi_k^2z^{-k-1}\,,\\
\tilde{q}(z)&:= \sum_{k=0}^{\infty}\Phi_k^{2\dagger}z^k
-\sum_{k=0}^{\infty}\Phi_k^1z^{-k-1}\,.
	\end{split}
\end{align}
The stress tensor of the symplectic boson system is then,
\begin{equation}\label{eq:scalar-stress-tensor}
T_{\rm B}(z) =\frac{1}{2}\text{tr}\left( :q(z)\partial\tilde{q}(z):
-:\tilde{q}(z)\partial q(z): \right)\,,
\end{equation}
where the colons denote normal ordering with respect to the SMT vacuum.
The corresponding Virasoro generators are defined by
\begin{equation}\label{eq:scalar-Virasoro-modes}
\mathcal{L}_m^{\rm B} =\oint \frac{dz}{2\pi i}\,z^{m+1}T_{\rm B}(z) \,.
\end{equation}
Substituting the mode expansions \eqref{eq:qtildeq-modes} into \eqref{eq:scalar-stress-tensor}, we can express the Virasoro generators entirely in terms of the scalar matrix oscillators of SMT.
For $n\geq 1$, they are given by
\begin{align}\label{eq:scalar-Virasoro-boson}
	\begin{split}
\mathcal{L}_{-n}^{ B} &=\sum_{k=0}^\infty\sum_{a=1}^2
\left(k+\frac{n+1}{2}\right)\text{tr}\!\left(\Phi_{n+k}^{a\dagger}\Phi_k^a\right)+\sum_{k=0}^{n-1} \left(\frac{n-1}{2}-k\right)
\text{tr}\left(\Phi_k^{1\dagger} \Phi_{n-1-k}^{2\dagger}\right)\,,\\
\mathcal{L}_{n}^{ B} &=\sum_{k=0}^\infty\sum_{a=1}^2
\left(k+\frac{n+1}{2}\right)\text{tr}\left(\Phi_k^{a\dagger}\Phi_{n+k}^a\right)-\sum_{k=0}^{n-1}\left(\frac{n-1}{2}-k\right)
\text{tr}\left(\Phi_k^1\Phi_{n-1-k}^2\right)\,.
	\end{split}
\end{align}

The chiral algebra associated with the free vector multiplet is realised by the small algebra of the $bc$ ghost system
\cite{Beem:2013sza}.
It is generated by the fermionic fields $b(z)$ and $\partial c(z)$, both of conformal dimension $h=1$.
Their nontrivial OPEs are
\begin{equation}\label{eq:fermion-chiral-OPE}
b(z)\partial c(w)\sim\frac{1}{(z-w)^2}\,, \qquad
\partial c(z)b(w)\sim-\frac{1}{(z-w)^2}\,.
\end{equation}
In analogy with the scalar sector, we realise these fields in terms of the SMT fermionic oscillators as
\begin{align}\label{eq:bc-modes}
	\begin{split}
b(z) &=\sum_{k=0}^\infty\sqrt{k+1} \left(
\psi_k^{1\dagger}z^k -\psi_k^2z^{-k-2} \right)\,,\\
\partial c(z) &= -\sum_{k=0}^\infty\sqrt{k+1} \left(
\psi_k^{2\dagger}z^k +\psi_k^1z^{-k-2} \right)\,.
	\end{split}
\end{align}
Using the canonical anticommutation relations of the SMT fermionic oscillators, one can verify that these mode expansions reproduce the OPEs in \eqref{eq:fermion-chiral-OPE}.
The canonical stress tensor of the fermionic sector is
\begin{equation}\label{eq:fermion-stress-tensor}
	T_{\rm F}(z)
	=-\text{tr}\left(:b(z)\partial c(z):\right)\,.
\end{equation}
Substituting the mode expansions \eqref{eq:bc-modes}
into the stress tensor and performing the contour integral,
we obtain the corresponding Virasoro generators.
For $n\geq1$, they are given by
\begin{eqnarray} \nonumber
\mathcal{L}_{-n}^{F} &=& \sum_{k=0}^\infty\sum_{a=1}^2
\sqrt{(k+1)(k+n+1)} \,\text{tr}\!\left( \psi_{k+n}^{a\dagger}\psi_k^a
\right) +\sum_{k=0}^{n-2} \sqrt{(k+1)(n-1-k)}
\,\text{tr}\!\left( \psi_k^{1\dagger}\psi_{n-2-k}^{2\dagger} \right)\,,\\ \label{eq:fermion-Virasoro-fermion} 
\mathcal{L}_{n}^{F} &=&\sum_{k=0}^\infty\sum_{a=1}^2
\sqrt{(k+1)(k+n+1)} \,\text{tr}\!\left( \psi_k^{a\dagger}\psi_{k+n}^a
\right) 
\\ \nonumber
&& \quad -\sum_{k=0}^{n-2} \sqrt{(k+1)(n-1-k)} \,\text{tr}\!\left(
\psi_{n-2-k}^2\psi_k^1 \right)\,. 
\end{eqnarray}
Combining the bosonic and fermionic contributions, the total Virasoro  generators are then 
\begin{equation}\label{eq:def-Virasoro}
\mathcal{L}_n = \mathcal{L}_{n}^B+\mL_n^F   \,.
\end{equation}
The \eqref{eq:scalar-Virasoro-boson}, \eqref{eq:fermion-Virasoro-fermion} and \eqref{eq:def-Virasoro} provide an explicit realisation of the Virasoro generators in terms of the matrix oscillators of the PSU$(1,1|2)$ SMT. 

A few comments are in order.
First, both the bosonic and fermionic Virasoro generators consist of two types of terms: those preserving the number of letters, denoted by $\mathcal{K}_n$, and those changing the number of letters by two, denoted by $\mathcal{P}_n$.
We therefore introduce the decomposition
\begin{equation}\label{eq:split-general}
	\mathcal{L}_n=\mathcal{K}_n+ \mathcal{P}_n, \qquad \mathcal{L}_{-n}=\mathcal{K}_{-n}+ \mathcal{P}_{-n} \,.
\end{equation}
It is worth noting that $\mathcal{K}_{-n}=\mathcal{K}_n^\dagger$,
whereas $\mathcal{P}_{-n}=-\mathcal{P}_n^\dagger$.
Consequently, the Virasoro generators do not satisfy the conventional Hermiticity relation $\mathcal{L}_{-n}=\mathcal{L}_n^\dagger$ with respect to the SMT Fock space inner product.
For $n>0$, $\mathcal{P}_n$ and $\mathcal{P}_{-n}$ consist of pair annihilation and pair creation terms, respectively.
For the global modes $n=0,\pm1$, the pair creation and annihilation terms vanish, and we recover the SU$(1,1)$ generators constructed in \cite{Baiguera:2020jgy}.
Second, the generators in \eqref{eq:def-Virasoro} satisfy the Virasoro algebra
\begin{equation}
[\mathcal{L}_n,\mathcal{L}_m] =(n-m)\mathcal{L}_{n+m}
	+\frac{c}{12}(n^3-n)\delta_{n+m,0}\,.
\end{equation}
An explicit verification of this algebra for the bosonic generators using the canonical commutation relations of the matrix oscillators is presented in Appendix \ref{append:Virasoro}.
The bosonic and fermionic contributions to the central charge are respectively
\begin{equation}
c_{\rm B}=-(N^2-1)\,, \qquad c_{\rm F}=-2(N^2-1)\,,
\end{equation}
giving the total central charge
\begin{equation}
	c=c_{\rm B}+c_{\rm F}=-3(N^2-1)\,.
\end{equation}
This agrees with the central charge of the chiral algebra associated with $\mathcal{N}=4$ SYM \cite{Bonetti:2016nma,Beem:2013sza}, as dictated by the relation
\begin{equation}
c=-12c_{\mathcal{N}=4}\,, \qquad
	c_{\mathcal{N}=4}=\frac{N^2-1}{4}\,.
\end{equation}

Finally, it is worth commenting on the role of the two scalar species in the construction of the Virasoro algebra.
Unlike the ordinary free scalar in two dimensional CFT which transforms in the spin $0$ representation, the symplectic bosons considered here transform in the spin $1/2$ representation.
For bosonic fields of this spin statistics, the simple pole in their OPE requires an antisymmetric pairing between the fields.
A non-degenerate pairing therefore requires at least two scalar species.
By contrast, the derivative of an ordinary free scalar admits a symmetric OPE pairing, allowing the stress tensor to be constructed from a single field.
In the present construction, the antisymmetric pairing between the two scalar species gives rise to the pair creation and annihilation terms in the Virasoro generators.
As shown in Appendix \ref{append:Virasoro}, these terms compensate for the finite summation corrections arising from the commutators of the number preserving terms and account for the central extension of the algebra.

\subsection{Action of the Virasoro generators on the Hamiltonian}

In this subsection, we investigate the action of the Virasoro generators on the elementary letters and the building blocks of the SU$(1,1)$ type SMT Hamiltonians.
We begin with their commutators with the matrix creation
and annihilation operators.

Using the canonical commutation relations of the scalar
oscillators, we obtain for $n>0$
\begin{align}\label{eq:Virasoro-action-scalar}
\begin{split}
[\mathcal{L}_{-n},\Phi_k^{a\dagger}]&=\left(k+\frac{n+1}{2}\right)
\Phi_{k+n}^{a\dagger}\,,\\
[\mathcal{L}_{n},\Phi_k^{a\dagger}] &=\left(k+\frac{1-n}{2}\right)
\begin{cases}
\Phi_{k-n}^{a\dagger}, & k\geq n\,,\\
\epsilon^{ab}\Phi_{n-1-k}^{b}, & 0\leq k\leq n-1\,,
\end{cases}\\
[\mathcal{L}_{n},\Phi_k^a] &=-\left(k+\frac{n+1}{2}\right)
\Phi_{k+n}^{a}\,,\\ 
[\mathcal{L}_{-n},\Phi_k^a] &=\left(k+\frac{1-n}{2}\right)
\begin{cases}
-\Phi_{k-n}^{a}, & k\geq n\,,\\
\epsilon^{ab}\Phi_{n-1-k}^{b\dagger}, & 0\leq k\leq n-1\,.
		\end{cases}
	\end{split}
\end{align}
Similarly, for the fermionic oscillators, we find
\begin{align}\label{eq:Virasoro-action-fermion}
	\begin{split}
[\mathcal{L}_{-n},\psi_k^{a\dagger}]&=\sqrt{(k+1)(k+n+1)}
\psi_{k+n}^{a\dagger}\,,\\
[\mathcal{L}_{n},\psi_k^{a\dagger}]&=\begin{cases}
\sqrt{(k+1)(k-n+1)}\psi_{k-n}^{a\dagger}, & k\geq n-1\,,\\
-\sqrt{(k+1)(n-1-k)}\epsilon^{ab}\psi_{n-2-k}^{b},& 0\leq k\leq n-2\,,
\end{cases}\\
[\mathcal{L}_{n},\psi_k^a]&=-\sqrt{(k+1)(k+n+1)}\psi_{k+n}^{a}\,,\\
[\mathcal{L}_{-n},\psi_k^a]&=\begin{cases}-\sqrt{(k+1)(k-n+1)}
\psi_{k-n}^{a}, & k\geq n-1\,,\\
-\sqrt{(k+1)(n-1-k)}\epsilon^{ab}\psi_{n-2-k}^{b\dagger},
& 0\leq k\leq n-2\,.
		\end{cases}
	\end{split}
\end{align}
We observe that the number preserving terms $\mathcal{K}_n$ shift the derivative mode number without changing the oscillator species.
The pair terms $\mathcal{P}_n$, on the other hand, mix creation and annihilation operators of different species.
For the global modes $n=\pm1$, the latter contributions vanish and we recover the transformation properties under the global SU$(1,1)$ algebra.
The mixing between creation and annihilation operators is thus a feature of the higher Virasoro modes.
This feature, however, represents a departure from the non-relativistic structure of SMT, since the higher Virasoro modes do not preserve the particle number.
Nevertheless, for a given Virasoro mode, the particle number changing contributions involve only a finite number of low lying oscillator modes, and no additional degrees of freedom are introduced.

We now turn to the building blocks of the interacting
Hamiltonian.
There are two formulations of the interacting Hamiltonian of the PSU$(1,1|2)$ SMT in the literature \cite{Baiguera:2021hky, Baiguera:2022pll}.
The one obtained from spherical reduction \cite{Ishiki:2006rt, Baiguera:2021hky, Baiguera:2020jgy} makes the SU$(2)_A$ automorphism symmetry manifest.
The latter, obtained by restricting the PSU$(1,2|3)$ Hamiltonian to the PSU$(1,1|2)$ subsector \cite{Baiguera:2022pll}, makes the supermultiplet structure of the interactions manifest.
In particular, the D-term and F-term blocks separately form $\mathcal{N}=2$ hypermultiplets.
For completeness, both formulations are collected in Appendix \ref{append:H}.

For our purpose, the second formulation is more convenient,
since the transformation properties of the blocks under the global symmetry algebra are manifest.
We will therefore investigate how the SU$(1,1)$ representations of these blocks are affected by the infinite dimensional extension to the Virasoro algebra.
Recall from Section \ref{ssec:letters-symmetry} that the scalar and fermionic letters transform in the spin $j=\frac{1}{2}$ and $j=1$ representations of SU$(1,1)$, respectively.
The corresponding weights of the blocks can be obtained from the action of $\mathcal{L}_0$,
\begin{equation}
[\mathcal{L}_0,(\mathcal{W}_I)_l] =-(l+j_I)(\mathcal{W}_I)_l\,,
\end{equation}
where $\mathcal{W}_I$ collectively denotes the D-term and F-term blocks.
With the mode convention adopted in Appendix \ref{append:H}, we find
\begin{equation}
	\begin{array}{c|cccccc}
\mathcal{W}_I
& \mathcal{B}_0 & \mathcal{B}_1^a & \mathcal{B}_2
& \mathcal{F}_0 & \mathcal{F}_1^a & \mathcal{F}_2
\\ \hline
j_I & 1 & \frac{1}{2} & 1
 & 2 & \frac{3}{2} & 1
	\end{array}
\end{equation}

To illustrate the action of the Virasoro generators on the blocks, let us consider the bosonic contribution to the F-term block $\mathcal{F}_2$,
\begin{equation}
(\mathcal{F}_2^B)_l =-\frac{1}{\sqrt{l+1}} \sum_{k=0}^{l}[\Phi_k^1,\Phi_{l-k}^2]\,.
\end{equation}
These blocks transform in the spin $j=1$ representation of SU$(1,1)$, as can be seen from
\begin{align}
	\begin{split}
[\mathcal{L}_{-1},(\mathcal{F}_2^B)_l] &=- \sqrt{l(l+1)} (\mathcal{F}_2^B)_{l-1}\,,\\
[\mathcal{L}_{1},(\mathcal{F}_2^B)_l]
&=-\sqrt{(l+1)(l+2)}(\mathcal{F}_2^B)_{l+1}\,.
	\end{split}
\end{align}
The transformation properties under the higher Virasoro modes are, however, different.
For instance, we find
\begin{equation}
	[\mathcal{L}_2,(\mathcal{F}_2^B)_0]
	=\frac{3}{2}
	\left(
	[\Phi_2^1,\Phi_0^2]+[\Phi_0^1,\Phi_2^2]
	\right)\,,
\end{equation}
which is not proportional to $(\mathcal{F}_2^B)_2$.
The action of the higher Virasoro modes thus generates new structures beyond the original set of blocks, even when only the particle number preserving contributions are considered.

The full Virasoro algebra constructed in the previous subsection is not a symmetry of the interacting Hamiltonian of SMT.
Nevertheless, its explicit oscillator realisation allows us to investigate the organisation of the spectrum in terms of Virasoro representations.
In the following section, we will focus on the protected states of the PSU$(1,1|2)$ SMT.

%%%%%%%%%%%%%%%%%%%%%%%%%%%%%%%%

\section{Protected ground states}
\label{sec:groundstates}

Although the Virasoro algebra constructed in Section \ref{sec:letters} is not a symmetry of the interacting Hamiltonian, we expect it to play a role in organising the protected ground states of SMT.
As discussed in Section \ref{ssec:SMTtochiral}, the SMT decoupling condition coincides with the Schur shortening conditions at the level of free letters.
The ground state condition $H_{\rm int}\ket{\Psi}=0$ ensures the vanishing of the one-loop anomalous dimension, so that the corresponding operators satisfy the Schur shortening conditions at this order.
The relation between the protected spectrum and the chiral algebra has been explored from various perspectives in \cite{Chang:2023ywj,Bonetti:2018fqz, Li:2023tyx, Gaberdiel:2025eaf}.
Here we investigate the Virasoro structure of the ground states directly in the Hamiltonian formulation of SMT.

\subsection{Virasoro descendants of the vacuum}\label{ssec:desc-vacuu}

We first consider the simplest class of Virasoro descendants, obtained by acting with a single Virasoro generator on the SMT vacuum $\ket{\Omega}$. 
Since the particle number preserving part $\mathcal{K}_{-n}$ annihilates the vacuum, only the pair creation terms contribute to these states.
Using the explicit realisation of the Virasoro generators constructed in Section \ref{ssec:Virasoro}, we obtain
\begin{align} \label{eq:single-descendant-explicit}
\begin{split}
\mL_{-n}\ket{\Omega} &=\sum_{k=0}^{n-1} \left(\frac{n-1}{2}-k\right)
\text{tr}\left( \Phi_k^{1\dagger}\Phi_{n-1-k}^{2\dagger}
\right)\ket{\Omega}\\
&\quad+\sum_{k=0}^{n-2} \sqrt{(k+1)(n-1-k)} \text{tr}\left(
\psi_k^{1\dagger}\psi_{n-2-k}^{2\dagger} \right)\ket{\Omega}\,.
	\end{split}
\end{align}
Thus, at any Virasoro level $n$, the single descendant states consist of single trace states containing two letters.

To determine whether these states are protected, it is sufficient to consider the lowest level state $\mL_{-2}\ket{\Omega}$.
Using the Virasoro commutation relation $[\mathcal{L}_{-1}, \mathcal{L}_{-n}] =(n-1)\mathcal{L}_{-n-1}$, and the fact that $\mathcal{L}_{-1} \ket{\Omega}=0$, we find
\begin{equation}
	\mathcal{L}_{-1}\mL_{-n}\ket{\Omega} =(n-1)\mL_{-n-1}\ket{\Omega}\,.
\end{equation}
It follows that
\begin{equation} \label{eq:single-descendant-recursion}
\mL_{-n}\ket{\Omega} =\frac{1}{(n-2)!} (\mathcal{L}_{-1})^{n-2} \mL_{-2}\ket{\Omega}\,.
\end{equation}
Since $\mathcal{L}_{-1}$ belongs to the global SU$(1,1)$ symmetry of the interacting Hamiltonian,  the protection of the entire tower of single Virasoro descendants therefore follows from the ground state condition for $\mL_{-2}\ket{\Omega}$.

Let us now examine the action of the interacting Hamiltonian on the level two descendant.
For convenience, we introduce its bosonic and fermionic contributions separately,
\begin{align}
	\begin{split}
\ket{B} = \frac{1}{2}\text{tr}\left(
\Phi_0^{1\dagger}\Phi_1^{2\dagger} -\Phi_1^{1\dagger}\Phi_0^{2\dagger}
\right)\ket{\Omega}\,,\qquad \ket{F} = \text{tr}\left(
\psi_0^{1\dagger}\psi_0^{2\dagger} \right)\ket{\Omega}\,.
	\end{split}
\end{align}
These states arise from the bosonic and fermionic pair creation terms in $\mathcal{P}_{-2}$ respectively such that $ \mL_{-2}\ket{\Omega}
=\mathcal{P}_{-2}\ket{\Omega} =\ket{B}+\ket{F}$.
Using the first representation of the interacting Hamiltonian with the ordering prescription specified in Appendix \ref{append:H}, we obtain
\begin{equation}
  H_{\rm int}\ket{B} =-H_{\rm int}\ket{F} =2\ket{B}-\ket{F}\,.
\end{equation}
Neither the bosonic nor the fermionic contribution is protected on its own.
Their contributions to the Hamiltonian action cancel in the Virasoro descendant, giving $H_{\rm int}\mL_{-2}\ket{\Omega}=0$.
Together with \eqref{eq:single-descendant-recursion}, this establishes that
\begin{equation}\label{eq:single-descendant-protected}
H_{\rm int}\mL_{-n}\ket{\Omega}=0\,, \qquad n\geq 2\,.
\end{equation}
All single Virasoro descendants of the vacuum are therefore ground states of the SMT interacting Hamiltonian at finite $N$.

It is instructive to compare this result with the bosonic SU$(1,1)$ SMT.
As observed in \cite{Baiguera:2020jgy,Auzzi:2026gan}, the field formulation of this subsector has a kinetic term which is linear in both time and spatial derivatives, resembling that of a $\beta$-$\gamma$ ghost system.
However, this subsector contains only one scalar species, and the state $\ket{B}$ cannot be constructed within its letter space.
Even in the PSU$(1,1|2)$ subsector, where both scalar species are present, $\ket{B}$ alone is not protected.
The protection of the Virasoro descendant relies on the cancellation between the bosonic and fermionic contributions under the action of the interacting Hamiltonian.
The ghost like features of the elementary fields are thus insufficient to establish a connection with the protected spectrum.

From the representation theoretic point of view, these states form a spin $j=2$ representation of the global SU$(1,1)$ algebra, with
\begin{equation}
\mL_0\mL_{-2}\ket{\Omega} =2\mL_{-2}\ket{\Omega}\,, \qquad
	\mL_1\mL_{-2}\ket{\Omega}=0\,.
\end{equation}
In the chiral algebra, this tower corresponds to the stress tensor and its holomorphic derivatives.
We have thus recovered this protected tower directly from the interacting Hamiltonian of SMT.

Having established the protection of the single Virasoro descendants, we now turn to states constructed by acting with multiple Virasoro generators on the vacuum.
The first nontrivial example appears at level $4$, where we have two independent Virasoro descendants, $\mL_{-4}\ket{\Omega}\,, \mL_{-2}^{\,2}\ket{\Omega}$.
While the former has already been shown to be protected, the protection of the latter does not follow from the global SU$(1,1)$ symmetry.
It is therefore instructive to examine the action of the interacting Hamiltonian on this state.

Unlike the single descendants, the state $\mL_{-2}^{\,2}\ket{\Omega}$ contains contributions with different numbers of letters.
Using the decomposition of the Virasoro generators into particle number preserving and pair creation terms,
we obtain
\begin{equation}
\mL_{-2}^{\,2}\ket{\Omega} =[\mathcal{K}_{-2}, \mathcal{P}_{-2}] \ket{\Omega} +\mathcal{P}_{-2}^{\,2}\ket{\Omega}\,.
\end{equation}
The first term contains two letters, whereas the second contains four letters.
Since the interacting Hamiltonian preserves the number of letters, the ground state conditions for these two contributions can be examined separately.

\subsection{Ground states at level $4$}

Motivated by the four letter contribution $\mathcal{P}_{-2}^{\,2} \ket{\Omega}$, we now consider the space of four letter states at level $4$.
Since the interacting Hamiltonian is invariant under SU$(2)_R$ and the automorphism SU$(2)_A$ \cite{Baiguera:2021hky}, its spectrum can be classified according to the representations of these two groups.
In this work, we focus on the singlet sector under both symmetries.
Before solving the ground state condition, we first determine the dimension of this subspace.

\subsubsection{Counting of states}\label{sssec:counting}

Recall that the scalar and fermionic letters carry holomorphic conformal dimensions \eqref{eq:holomorphic-dimension}. 
For states containing four letters at level $4$, the number of fermionic letters must be even.
There are therefore three possible letter configurations, with the following constraints on their derivative mode numbers:
\begin{equation}\label{eq:level-four-letter-content}
	\begin{array}{c|c|c}
\text{Letter content} & \text{Level constraint} & \text{Total number of derivatives}
		\\ \hline
4\Phi  & \displaystyle\sum_{i=1}^{4} \left(n_i+\frac{1}{2}\right)=4 & 2
		\\[6pt]
2\Phi+2\psi & \displaystyle\sum_{i=1}^{2} \left(n_i+\frac{1}{2}\right)
+\sum_{i=3}^{4}(n_i+1)=4 & 1
		\\[6pt]
4\psi & \displaystyle\sum_{i=1}^{4}(n_i+1)=4 & 0
	\end{array}
\end{equation}
Since the gauge group is SU$(N)$, the trace of an individual letter vanishes.
The only possible trace structures are thus a single trace containing four letters and a product of two traces each containing two letters.
These correspond to the partitions $(4)$ and $(2,2)$ of the integer $4$, respectively.
Throughout this section, we restrict ourselves to $N\geq 4$, so that no additional finite $N$ trace relations arise among these states (See \cite{deMelloKoch:2026plq} for a recent review).

Following the character counting methods developed in \cite{Bianchi:2006ti, Dolan:2007rq}, we introduce the generating function
\begin{equation} \label{eq:level-four-counting-function}
\mathcal{I}(x,r,t,y) =\mathrm{Tr}_{\mathcal{H}_4}
\left( x^{2\mL_0}r^{2R_0}t^{2\mathfrak{R}_{0}}y^{N_\psi} \right)\,,
\end{equation}
where $\mathcal{H}_4$ denotes the space of gauge invariant states containing four letters.
Here $r$ and $t$ are the fugacities associated with the Cartan generators of SU$(2)_R$ and SU$(2)_A$, respectively, while $y$ keeps track of the number of fermionic letters $N_\psi$.
The contribution from a permutation cycle of length $k$ is given by
\begin{equation}\label{eq:cycle-contribution}
A_k(x,r,t,y) =\frac{x^k}{1-x^{2k}}(r^k+r^{-k}) +(-1)^{k-1}y^k
\frac{x^{2k}}{1-x^{2k}}(t^k+t^{-k})\,.
\end{equation}
The factor $(-1)^{k-1}$ in the fermionic contribution accounts for the sign arising from the cyclic permutation of $k$ fermionic letters.
The denominators encode the derivative towers of the elementary letters.

We first consider the single trace states corresponding to partition $[4]$.
Using Burnside's lemma, the generating function for the trace structure is obtained by averaging over the cyclic group $\mathbb{Z}_4$,
\begin{equation}\label{eq:single-trace-counting}
\mathcal{I}_{[4]} =\frac{1}{4} \left(A_1^4+A_2^2+2A_4\right)\,.
\end{equation}
Extracting the coefficient of $x^8$, corresponding to level $4$, we obtain
\begin{align}\label{eq:single-trace-character}
	\begin{split}
[x^8]\mathcal{I}_{[4]} &=3(r^4+r^{-4})+10(r^2+r^{-2})+16\\
&\quad+y^2\Big[ 6(r^2+r^{-2})(t^2+t^{-2}) +12(r^2+r^{-2})
+12(t^2+t^{-2})+24 \Big]\\ &\quad+y^4(t^2+t^{-2}+2)\,.
	\end{split}
\end{align}
The states with vanishing Cartan charges under both SU$(2)_R$ and SU$(2)_A$ are counted by
\begin{equation}\label{eq:single-trace-zero-weight}
[r^0t^0][x^8]\mathcal{I}_{[4]}=16+24y^2+2y^4\,.
\end{equation}
Similarly, for the double trace states corresponding to partition $(2,2)$, we must take into account the cyclic permutations within each trace as well as the interchange of the two traces.
The corresponding generating function is
\begin{equation} \label{eq:double-trace-counting}
\mathcal{I}_{(2,2)} =\frac{1}{8} \left(A_1^4+2A_1^2A_2 +3A_2^2+2A_4\right)\,.
\end{equation}
Extracting the states at level $4$ with vanishing Cartan charges gives
\begin{equation}\label{eq:double-trace-zero-weight}
[r^0t^0][x^8]\mathcal{I}_{(2,2)} =11+12y^2+y^4\,.
\end{equation}
Combining the single and double trace contributions, we find a total of $66$ states with vanishing Cartan charges.

States with the vanishing R-charge and the automorphism Cartan generator are not necessarily singlets under the full SU$(2)_R$ and SU$(2)_A$ symmetry groups.
To extract the multiplicities of the singlet representations, we perform the character projection for both SU$(2)_R$ and SU$(2)_A$.
For each trace structure $\lambda$, we define
\begin{equation}\label{eq:singlet-projection}
d_\lambda(y) =[r^0t^0][x^8](1-r^2)(1-t^2) \mathcal{I}_\lambda\,,
\qquad \lambda\in\{(4),(2,2)\}\,.
\end{equation}
This yields
\begin{equation}
d_{(4)}(y)=6+6y^2+y^4\,, \qquad d_{(2,2)}(y)=4+3y^2+y^4\,.
\end{equation}
The dimension of the singlet subspace is therefore
\begin{equation} 	\label{eq:singlet-dimension}
\dim\mathcal{H}_{\mathrm{singlet}} =\left.
\left(d_{(4)}(y)+d_{(2,2)}(y)\right) \right|_{y=1} =21\,.
\end{equation}
The numbers of singlet states for the different letter contents and trace structures are summarised in Table \ref{tab:level-four-singlets}.

\begin{table}[htbp]
	\centering
	\begin{tabular}{c|ccc}
		\hline
		Letter content & Single trace & Double trace & Total\\
		\hline
		$4\Phi$       & 6  & 4 & 10\\
		$2\Phi+2\psi$ & 6  & 3 & 9\\
		$4\psi$       & 1  & 1 & 2\\
		\hline
		Total         & 13 & 8 & 21\\
		\hline
	\end{tabular}
	\caption{The numbers of four letter singlet states
		at level $4$, classified according to their letter
		contents and trace structures.}
	\label{tab:level-four-singlets}
\end{table}

An explicit basis for these $21$ states is given in Appendix \ref{appendix:21basis}.
Since this subspace is closed under the action of the interacting Hamiltonian, the ground state condition can now be solved within this finite dimensional space.

\subsubsection{Solutions of the ground state condition}
\label{sssec:groundstate}

Having constructed the basis of the four letter singlet subspace, we now examine the action of the interacting Hamiltonian on these states.
The colour contractions can be evaluated using the Fierz identity
\begin{equation}\label{eq:fierz-identity}
\sum_{A=1}^{N^2-1}(T^A)^i{}_j(T^A)^k{}_l =\delta^i_l\delta^k_j
-\frac{1}{N}\delta^i_j\delta^k_l\,,
\end{equation}
where $T^A$ are the generators of SU$(N)$ normalised as $\text{tr} (T^AT^B) =\delta^{AB}$.
This leads to the following identities:
\begin{align} \label{eq:trace-splitting-joining}
\begin{split}
\sum_A\text{tr}(T^AU)\text{tr}(T^AV) &=\text{tr}(UV)
-\frac{1}{N}\text{tr}(U)\text{tr}(V)\,, \\
\sum_A\text{tr}(T^AUT^AV) &=\text{tr}(U)\text{tr}(V)
-\frac{1}{N}\text{tr}(UV)\,.
	\end{split}
\end{align}
These identities account for the splitting and joining of traces under the action of the interacting Hamiltonian.
Note that the $1/N$ terms in these identities arise from the traceless nature of the SU$(N)$ generators and should be distinguished from the finite $N$ trace relations \cite{procesi1976invariant, deMelloKoch:2026plq}, which impose linear dependencies among multi-trace operators.
The former affect the action of the Hamiltonian, whereas the latter reduce the dimension of the space of independent states.

To illustrate the colour structure of the interactions, we consider a single trace operator of the form $\text{tr}(XUYV)$, $U,V,X,Y$ denote products of bosonic letters.
The colour contractions arising from the commutator interactions take the form
\begin{equation}
I_1(X,U,Y,V) =\sum_A\text{tr} \left([T^A,X]U[T^A,Y]V\right)\,.
\end{equation}
Using \eqref{eq:trace-splitting-joining}, the above expression can be split into:
\begin{align} \label{eq:single-trace-interaction}
	\begin{split}
I_1(X,U,Y,V) &=\text{tr}(XU)\text{tr}(YV) -\text{tr}(XUY)\text{tr}(V)\\
&\quad-\text{tr}(U)\text{tr}(YVX) +\text{tr}(XV)\text{tr}(YU)\,.
	\end{split}
\end{align}
For adjacent letters in a single trace of length four, we may set $U=\mathbbm{1}$ and $V=ZW$.
Using the tracelessness of the elementary letters, we find
\begin{equation}
I_1(X,\mathbbm{1},Y,ZW) =-N\text{tr}(YZWX) -\text{tr}(XY)\text{tr}(ZW)\,.
\end{equation}
For non-adjacent letters, we instead obtain
\begin{equation}
I_1(X,Z,Y,W) =\text{tr}(XZ)\text{tr}(YW) +\text{tr}(XW)\text{tr}(YZ)\,.
\end{equation}
Taking into account the overall $1/N$ factor in the interacting Hamiltonian, the trace preserving contributions are of order one, whereas the trace splitting contributions are suppressed by $1/N$, resulting in the first formula of \eqref{eq:trace-splitting-joining}.

Similarly, for interactions between letters belonging to different traces, the colour contractions take the form
\begin{align}\label{eq:double-trace-interaction}
	\begin{split}
I_2(X,Z,Y,W)&= \sum_A\text{tr}([T^A,X]Z) \text{tr}([T^A,Y]W) \\
		&=\text{tr}(XZYW)-\text{tr}(XZWY)-\text{tr}(XYWZ)+\text{tr}(XWYZ)\,.
	\end{split}
\end{align}
This contribution joins the two traces into a single trace and is also suppressed by $1/N$, resulting in the second formula of \eqref{eq:trace-splitting-joining}.
Note that the $1/N$ terms in the SU$(N)$ Fierz identity cancel in both $I_1$ and $I_2$.
The suppression of trace splitting and joining instead arises from the overall $1/N$ factor in the interacting Hamiltonian.
For interactions involving fermionic letters, the corresponding contractions must be evaluated with the appropriate Grassmann signs.

We now apply the colour contraction identities to the basis given in Appendix \ref{appendix:21basis}.
For convenience, we collectively denote the single and double trace operators by
\begin{align}\label{eq:level-four-basis-notation}
\begin{split}
\left\{e_I^{(4)} \right\} &=\left( s_1^{(4)},\ldots,s_6^{(4)}, m_1^{(4)}, \ldots,m_6^{(4)},f^{(4)} \right)\,,\\
\left\{ e_{\dot I}^{(2,2)} \right\} &=\left( s_1^{(2,2)},\ldots,s_4^{(2,2)},
m_1^{(2,2)},\ldots,m_3^{(2,2)},f^{(2,2)} \right)\,,
	\end{split}
\end{align}
where $I=1,\ldots,13$ and $\dot I=1,\ldots,8$.
The corresponding basis states are
\begin{equation}
\ket{e_I^{(4)}}=e_I^{(4)}\ket{\Omega}\,, \qquad \ket{e_{\dot I}^{(2,2)}}
	=e_{\dot I}^{(2,2)}\ket{\Omega}\,.
\end{equation}

The action of the interacting Hamiltonian on these states takes the form
\begin{align} \label{eq:level-four-hamiltonian-action}
	\begin{split}
H_{\rm int}\ket{e_I^{(4)}} &=\sum_{J=1}^{13}A_{JI}\ket{e_J^{(4)}}
+\frac{1}{N}\sum_{\dot J=1}^{8} E_{\dot J I}\ket{e_{\dot J}^{(2,2)}}\,,\\
H_{\rm int}\ket{e_{\dot I}^{(2,2)}} &=\frac{1}{N}\sum_{J=1}^{13}
C_{J\dot I}\ket{e_J^{(4)}} +\sum_{\dot J=1}^{8} B_{\dot J\dot I}\ket{e_{\dot J}^{(2,2)}}\,.
	\end{split}
\end{align}
Here the first index of each matrix labels the  output state, while the second labels the input state.
In this subspace spanned by $e_I$ and $e_{\dot{I}}$, the interacting Hamiltonian is thus represented by the block matrix
\begin{equation} \label{eq:level-four-hamiltonian-matrix}
H_{\rm int}=H_0+\frac{1}{N}H_1\,, \qquad H_0= \begin{pmatrix}
A&0\\ 0&B \end{pmatrix}\,, \qquad
H_1= \begin{pmatrix}
		0&C\\
		E&0
	\end{pmatrix}\,.
\end{equation}
The $N$-independent matrices $A$ and $B$ describe the planar interactions within the single and double trace subspaces, whereas $C$ and $E$ describe the joining and splitting of traces. 
Their explicit expressions are collected in Appendix \ref{append:Hmatrix}.

To determine the ground states of the interacting Hamiltonian, we consider a general state in the singlet subspace,
\begin{equation}\label{eq:level-four-general-state}
\ket{\Psi} =\sum_{I=1}^{13}u_I\ket{e_I^{(4)}} +\sum_{\dot I=1}^{8}v_{\dot I} \ket{e_{\dot I}^{(2,2)}}\,.
\end{equation}
The ground state condition $H_{\rm int}\ket{\Psi}=0$ then reduces to
\begin{equation} \label{eq:level-four-ground}
Au+\frac{1}{N}Cv=0\,, \qquad Bv+\frac{1}{N}Eu=0\,.
\end{equation}
An important property of the single trace block $A$ is that it is invertible, since 
\begin{equation}
	\det A=\frac{31640625}{32}\neq 0\,.
\end{equation}
Solving the first equation of \eqref{eq:level-four-ground} for $u$ and substituting the result into the second, we obtain
\begin{equation}\label{eq:effective-double-trace-equation}
	\left(B-\frac{1}{N^2}EA^{-1}C\right)v=0\,.
\end{equation}
The original ground state problem in the $21$ dimensional space thus reduces to an $8$ dimensional problem in the double trace subspace.
In the planar limit, the ground state condition reduces to $Bv=0$.
We find that $\dim\ker B=4$.
Furthermore, the four independent vectors spanning $\ker B$ also satisfy
\begin{equation}\label{eq:common-kernel-condition}
	EA^{-1}Cv=0\,,\qquad v\in\ker B\,.
\end{equation}
They therefore remain solutions of \eqref{eq:effective-double-trace-equation} at finite $N$.

To establish that there are no additional solutions, we consider the minor of the matrix in \eqref{eq:effective-double-trace-equation} associated with the set of indices $\mathcal{J}=\{1,2,5,6\}$.
We find
\begin{equation}
\det\left[ \left(B-\frac{1}{N^2}EA^{-1}C\right)_{\mathcal{J},\mathcal{J}}
\right] =4+\frac{8}{5N^2}\neq0\,.
\end{equation}
The dimension of the kernel is thus exactly four, and we obtain
\begin{equation}\label{eq:number-of-protected-states}
\dim\ker H_{\rm int} =\dim\ker H_0=4
\end{equation}
within the singlet subspace under consideration.

For later convenience, we choose a basis of the ground state subspace consisting of the four states $\ket{Y_i}$.
Using the basis of creation operators given in Appendix \ref{appendix:21basis}, the first two states are explicitly given by
\begin{eqnarray}  \nonumber
\ket{Y_1} &= &\bigg[ -s_1^{(2,2)}-s_2^{(2,2)} +\frac{1}{2}s_3^{(2,2)}
-\frac{1}{2}s_4^{(2,2)}+\frac{1}{N}\Big( 2s_1^{(4)}-s_2^{(4)}+2s_3^{(4)}
-s_4^{(4)}-s_5^{(4)}+s_6^{(4)} \Big) \bigg]\ket{\Omega}\,, \\[4pt] \label{eq:level-four-ground-states-1}
\ket{Y_4} &=&\bigg[ -\frac{1}{2}s_2^{(2,2)} +\frac{1}{4}s_4^{(2,2)}
+m_2^{(2,2)}+f^{(2,2)} \\  \nonumber
&&\quad+\frac{1}{200N}\Big( -52s_1^{(4)}+26s_2^{(4)}+70s_3^{(4)}
+18s_4^{(4)}+18s_5^{(4)}-18s_6^{(4)}
\\ \nonumber & &\qquad\qquad +49\sqrt{2}(m_1^{(4)}-m_2^{(4)})
+57m_4^{(4)}-114m_5^{(4)} +57m_6^{(4)}-204f^{(4)} \Big) \bigg]\ket{\Omega}\,.
\end{eqnarray}
The remaining two ground states are given by
\begin{eqnarray} \nonumber
\ket{Y_2} &=&\bigg[ \sqrt{2}m_1^{(2,2)}+m_3^{(2,2)} +\frac{1}{50N}\Big( 4s_1^{(4)}-2s_2^{(4)}+10s_3^{(4)}
+14s_4^{(4)}+14s_5^{(4)}-14s_6^{(4)} 
\\ \nonumber &&\qquad\qquad +27\sqrt{2}(m_1^{(4)}-m_2^{(4)})
+11m_4^{(4)}-22m_5^{(4)} +11m_6^{(4)}-92f^{(4)} \Big)\bigg]\ket{\Omega}\,,
\\[4pt] \label{eq:level-four-ground-states-2}
\ket{Y_3} &=&\bigg[ -2s_1^{(2,2)}+3s_2^{(2,2)} +s_3^{(2,2)} +\frac{3}{2}s_4^{(2,2)}
\\ \nonumber
&&\quad+\frac{1}{20N}\Big( 36s_1^{(4)}-18s_2^{(4)}-30s_3^{(4)}
+6s_4^{(4)}+6s_5^{(4)}-6s_6^{(4)} \\ \nonumber
&& \qquad\qquad +3\sqrt{2}(m_1^{(4)}-m_2^{(4)})
-21m_4^{(4)}+42m_5^{(4)} -21m_6^{(4)}+12f^{(4)} \Big)
		\bigg]\ket{\Omega}\,.
\end{eqnarray}

All four ground states consist of a double trace contribution and a single trace correction of order $1/N$.
In the trace basis adopted here, these expressions are exact, with no further corrections at higher orders in $1/N$.
In the following subsection, we investigate the relation between these ground states and the Virasoro algebra constructed in Section \ref{ssec:Virasoro}.

\subsubsection{Virasoro interpretation of the ground states}
\label{sssec:Vira-gr-st}

Having determined the four independent ground states of the interacting Hamiltonian, we now examine their relation to the Virasoro algebra constructed in Section \ref{ssec:Virasoro}.
Let us first return to the Virasoro descendant $\mL_{-2}^{\,2} \ket{\Omega}$ discussed in Section \ref{ssec:desc-vacuu}.
Its four letter contribution can be expressed in terms of the double trace basis as
\begin{equation}\label{eq:virasoro-seed-level-four}
\mathcal{P}_{-2}^{\,2}\ket{\Omega} =\left( -\frac{1}{2}s_2^{(2,2)}
+\frac{1}{4}s_4^{(2,2)} +m_2^{(2,2)} +f^{(2,2)} \right)\ket{\Omega}\,.
\end{equation}
Using the Hamiltonian matrices obtained in the previous subsection, we find
\begin{equation}\label{eq:virasoro-seed-protection}
H_0\mathcal{P}_{-2}^{\,2}\ket{\Omega}=0\,, \qquad
H_1\mathcal{P}_{-2}^{\,2}\ket{\Omega}\neq0\,.
\end{equation}
Since the interacting Hamiltonian preserves the number of letters, \eqref{eq:virasoro-seed-protection} also implies that $H_{\rm int}\mathcal L_{-2}^2|\Omega\rangle\neq 0$ at finite $N$. 
Together with \eqref{eq:single-descendant-protected}, this establishes that $[H_{\rm int},\mathcal L_{-2}]\neq 0$.
Thus, the four letter contribution to the Virasoro descendant is a ground state of the planar Hamiltonian, but is no longer protected at finite $N$.

Comparing \eqref{eq:virasoro-seed-level-four} with \eqref{eq:level-four-ground-states-1}, we observe that the ground state $\ket{Y_4}$ takes the form
\begin{equation}\label{eq:virasoro-seed-completion}
\ket{Y_4} = \left( \mathcal{P}_{-2}^{\,2} +\frac{1}{N}\Delta_4
	\right)\ket{\Omega}\,,
\end{equation}
where $\Delta_4$ consists entirely of single trace creation operators with coefficients independent of $N$.
The ground state condition then gives
\begin{equation}\label{eq:virasoro-completion-condition}
H_0\Delta_4\ket{\Omega} =-H_1\mathcal{P}_{-2}^{\,2}\ket{\Omega}\,,
\qquad H_1\Delta_4\ket{\Omega}=0\,.
\end{equation}
The first relation determines the single trace correction, while the second ensures that no further corrections at higher orders in $1/N$ are required.
Since the single trace block $A$ is invertible, this completion is unique once the double trace contribution is fixed.

This observation suggests a way of constructing protected states of SMT using the Virasoro generators.
Although the higher Virasoro generators do not commute with the interacting Hamiltonian, they can be used to identify candidates for planar ground states.
We refer to such planar ground states obtained from Virasoro descendants as \emph{Virasoro seeds}.
The nonplanar interactions then determine the corrections required to complete these seeds into ground states at finite $N$.

Let us now consider the remaining three ground states.
The state $\ket{Y_1}$ admits a different interpretation in terms of Virasoro descendants.
To see this, we introduce the level two four letter state
\begin{align} \label{eq:scalar-protected-primary}
	\begin{split}
\ket{R} =\bigg[ &\text{tr} \left(\Phi_0^{1\dagger} \right)^2
\text{tr} \left(\Phi_0^{2\dagger} \right)^2 -\left(\text{tr}
(\Phi_0^{1\dagger}\Phi_0^{2\dagger})\right)^2 +\frac{1}{N}\text{tr}
\left([\Phi_0^{1\dagger}, \Phi_0^{2\dagger}]^2\right) \bigg]\ket{\Omega}\,.
	\end{split}
\end{align}
Using the oscillator realisation of the Virasoro generators, we find
\begin{equation}\label{eq:constraint-Rprimary}
\mL_0\ket{R}=2\ket{R}\,, \qquad \mL_n\ket{R}=0\,,\qquad n>0\,.
\end{equation}
The ground state $\ket{Y_1}$ can then be reproduced by acting twice with the global conformal generator $\mL_{-1}$,
\begin{equation}\label{eq:Y1-descendant}
\ket{Y_1} =\frac{1}{4}\mL_{-1}^{\,2}\ket{R}\,.
\end{equation}
Since $\mL_1$ commutes with the interacting Hamiltonian, the protection of $\ket{Y_1}$ implies	$H_{\rm int}\ket{R}=0$. 
We therefore identify $\ket{R}$ as a protected Virasoro primary of conformal dimension $h=2$, whose global conformal descendant gives rise to
$\ket{Y_1}$.

The remaining two ground states, $\ket{Y_2}$ and $\ket{Y_3}$, can be understood in terms of composite operators constructed from protected two letter states.
We introduce the bilinear Virasoro primary operators
\begin{equation}\label{eq:bilinear-currents}
J^{ab} =\text{tr} (\Phi_0^{a\dagger}\Phi_0^{b\dagger})\,, \qquad
G^{a\alpha} =\text{tr} (\Phi_0^{a\dagger}\psi_0^{\alpha\dagger})\,,
\end{equation}
which are subject to 
\begin{equation}
\mL_n J^{ab}\ket{\Omega} =\mL_n G^{a\alpha}\ket{\Omega}=0\,, \qquad n>0\,.
\end{equation}
where $a,b$ are SU$(2)_R$ indices and $\alpha$ is an SU$(2)_A$ index.
The operators $J^{ab}=J^{ba}$ transform in the $(\mathbf{3},\mathbf{1})$ representation of SU$(2)_R\times$SU$(2)_A$, whereas $G^{a\alpha}$ transform in the $(\mathbf{2},\mathbf{2})$ representation.

For convenience, following the convention of \cite{Baiguera:2020mgk}, we introduce the adjoint action of the global conformal generators on creation operators,
\begin{equation}
(\mL_n)_D\mathcal{O}=[\mL_n,\mathcal{O}]\,, \qquad n=0,\pm1\,.
\end{equation}
In particular, the action of $(\mL_{-1})_D$ on $J^{ab}$ and $G^{a\alpha}$ gives
\begin{align}
	\begin{split}
(\mL_{-1})_D J^{ab} &=[\mL_{-1},J^{ab}]=\text{tr}\left( \Phi_1^{a\dagger}\Phi_0^{b\dagger}
+\Phi_0^{a\dagger}\Phi_1^{b\dagger} \right)\,, \\ 
(\mL_{-1})_D G^{a\alpha} &=[\mL_{-1},G^{a\alpha}]=\text{tr}\left( \Phi_1^{a\dagger} \psi_0^{\alpha\dagger} +\sqrt{2}\Phi_0^{a\dagger}\psi_1^{\alpha\dagger}
\right)\,.
	\end{split}
\end{align}
We first consider the singlet composite constructed from $G^{a\alpha}$ and its derivative.
In terms of the double trace basis, we find
\begin{equation}
  -\epsilon_{ab}\epsilon_{\alpha\beta} G^{a\alpha} (\mL_{-1})_D  G^{b\beta} =\sqrt{2}m_1^{(2,2)}+m_3^{(2,2)}\,.
\end{equation}
Comparing with \eqref{eq:level-four-ground-states-2}, we observe that $\ket{Y_2}$ takes the form
\begin{equation}\label{eq:Y2-composite}
 \ket{Y_2} =\left( -\epsilon_{ab}\epsilon_{\alpha\beta}
G^{a\alpha} (\mL_{-1})_D  G^{b\beta}+\frac{1}{N}\Delta_2 \right)\ket{\Omega}\,,
\end{equation}
where $\Delta_2$ is the corresponding single trace correction.

To understand the ground state $\ket{Y_3}$, it is convenient to introduce the SU$(2)_R$ invariant contraction of two triplet operators,
\begin{equation}\label{eq:triplet-contraction}
I(J,K)=\frac{1}{2}\left( J^{11}K^{22}+J^{22}K^{11} \right)-J^{12}K^{12}\,.
\end{equation}
At level $4$, two independent singlet composites can be constructed from $J^{ab}$ and its derivatives, namely $I(J,(\mL_{-1})_D ^2 J)$ and
$I((\mL_{-1})_D  J, (\mL_{-1})_D  J)$.
Their expressions in terms of the double trace basis are
\begin{align}
	\begin{split}
I(J,(\mL_{-1})_D^2 J) &=-2s_1^{(2,2)}+s_3^{(2,2)}\,,\\
I( (\mL_{-1})_D  J, (\mL_{-1})_D J) &=-2s_2^{(2,2)}-s_4^{(2,2)}\,.
	\end{split}
\end{align}
We thus identify $\ket{Y_3}$ as
\begin{equation}\label{eq:Y3-composite}
\ket{Y_3} =\left( I(J,(\mL_{-1})_D ^2 J) -\frac{3}{2}I( (\mL_{-1})_D  J, (\mL_{-1})_D  J)
+\frac{1}{N}\Delta_3 \right)\ket{\Omega}\,,
\end{equation}
where $\Delta_3$ again consists entirely of single trace creation operators.

Having identified the structure of the four ground states, we now summarise their transformation properties under the Virasoro algebra.
The state $\ket{Y_1}$ is a global conformal descendant of the protected Virasoro primary $\ket{R}$ due to \eqref{eq:constraint-Rprimary},
while $\ket{Y_4}$ is constructed from a Virasoro seed together with its finite $N$ correction.

The planar contributions to $\ket{Y_2}$ and $\ket{Y_3}$ admit a different interpretation in terms of quasiprimary composites of lower weight Virasoro primaries and their derivatives.
Using the global conformal algebra, we obtain
\begin{align}
	\begin{split}
(\mL_1)_D(\mL_{-1})_D J^{ab} &=2J^{ab}\,,\\
(\mL_1)_D(\mL_{-1})_D^2 J^{ab} &=6(\mL_{-1})_D J^{ab}\,,\\
(\mL_1)_D(\mL_{-1})_D G^{a\alpha} &=3G^{a\alpha}\,.
	\end{split}
\end{align}
These relations explain the particular combinations of the double trace contributions in \eqref{eq:Y2-composite} and \eqref{eq:Y3-composite}
from the quasiprimary condition.
Remarkably, this property is preserved by the single trace corrections at finite $N$.
Using the explicit expressions of the ground states, we find
\begin{equation}
\mL_1\ket{Y_i}=0\,,\qquad \mL_2\ket{Y_i}\neq0\,,\qquad i=2,3,4\,.
\end{equation}
Thus, among the four ground states, $\ket{Y_1}$ is a descendant of a Virasoro primary, whereas $\ket{Y_2}$, $\ket{Y_3}$ and $\ket{Y_4}$ are
quasiprimary states of conformal weight $h=4$.

We have thus identified three ways in which the Virasoro algebra enters the construction of the protected spectrum of SMT: through descendants of
protected primaries, through quasiprimary composites, and through the finite $N$ completion of Virasoro seeds.
These results illustrate how the Virasoro algebra can be used to organise the ground states of SMT, even though it is not a symmetry of the interacting Hamiltonian.

%%%%%%%%%%%%%%%%%%%%%%%%%%%%%%%%%%%%%%%%%%%%%%%%%%%
\subsection{Comparison with the BHR construction}
\label{sec:BHR}

The ground states obtained in the previous section can also be studied in the operator picture.
The construction of protected operators and the mixing between single and multiple trace operators at finite $N$ have been extensively studied in \cite{Ryzhov:2001bp, DHoker:2001jzy, Bianchi:2002rw, DHoker:2003csh}.
Here we employ the representation theoretic methods developed in
\cite{Brown:2007xh, Brown:2008ij,Lewis-Brown:2020nmg} and focus on the state $\ket{Y_4}$ to examine whether the finite $N$ correction to the Virasoro seed can be reproduced independently from the one-loop mixing operator.

In the BHR construction, gauge invariant operators are obtained by contracting the colour indices of tensor products of elementary letters according to permutations.
For a tensor product of $n$ letters, we denote the corresponding trace contraction by $\mathcal{T}_{\sigma}$, where $\sigma\in S_n$.
The permutation action on the letters is graded, such that the exchange of two letters $X$ and $Y$ is given by
\begin{equation}
\Pi_{12}(X\otimes Y) =(-1)^{|X||Y|}Y\otimes X\,,
\end{equation}
where $|X|$ denotes the Grassmann parity of $X$.

To establish the correspondence with the BHR construction, we express the pair creation operator $\mathcal{P}_{-2}$ in terms of a graded symmetric tensor product,
\begin{equation}
\widehat{\mathcal{P}}_{-2} =\frac{1+\Pi_{12}}{2} \left[ \frac{1}{2}\left(
\Phi_0^{1\dagger}\otimes\Phi_1^{2\dagger} -\Phi_1^{1\dagger} \otimes\Phi_0^{2\dagger} \right)+\psi_0^{1\dagger} \otimes\psi_0^{2\dagger} \right]\,.
\end{equation}
By construction, we have
\begin{equation}
\Pi_{12}\widehat{\mathcal{P}}_{-2} =\widehat{\mathcal{P}}_{-2}\,,
\qquad \mathcal{T}_{(12)}(\widehat{\mathcal{P}}_{-2}) =\mathcal{P}_{-2}\,.
\end{equation}
Consequently, the four letter Virasoro seed is given by
\begin{equation}\label{eq:BHR-virasoro-seed}
\mathcal{P}_{-2}^{\,2} =\mathcal{T}_{(12)(34)} \left( \widehat{\mathcal{P}}_{-2} \otimes\widehat{\mathcal{P}}_{-2} \right)\,.
\end{equation} 
Since $\widehat{\mathcal{P}}_{-2}$ is invariant under the graded permutation of its two letters, the $S_4$ orbit of $\widehat{\mathcal{P}}_{-2}\otimes \widehat{\mathcal{P}}_{-2}$ is generated by the three possible pairings of the four letters.
The resulting representation decomposes as $[4]\oplus[2,2]$. 

The one-loop mixing operator in the BHR construction is expressed in terms of projectors onto the irreducible representations of two singleton modules.
The corresponding two letter Hamiltonian is given by
\begin{equation}\label{eq:BHR-two-letter-Hamiltonian}
h_{12}=2\sum_{j=0}^{\infty}h(j)\mathbb{P}_j\,, \qquad
h(j)=\sum_{k=1}^{j}\frac{1}{k}\,,
\end{equation}
with $h(0)=0$.
Here $\mathbb{P}_j$ denotes the projector onto the $j$-th irreducible module in the tensor product of two singleton representations.
Using the harmonic action of the one-loop dilatation operator \cite{Beisert:2003jj}, we find $h_{12}\widehat{\mathcal{P}}_{-2}=0$.
The tensor $\widehat{\mathcal{P}}_{-2}$ therefore belongs to the $j=0$ module.
This provides an independent explanation of the protection of $\mathcal{P}_{-2}\ket{\Omega}$ obtained in Section \ref{ssec:desc-vacuu}.

To determine the finite $N$ correction to the four letter Virasoro seed, we use the non-planar mixing formula of the BHR construction.
The colour contractions allow the one-loop mixing operator to act on letters belonging to different traces, thereby generating single trace contributions from \eqref{eq:BHR-virasoro-seed}.
In performing this computation, we retain the full mixing between the scalar and fermionic letters.

For a four letter tensor $v$ with colour contraction specified by $\alpha\in S_4$, the action of the one-loop mixing operator can be written as
\begin{equation} \label{eq:BHR-mixing-action}
\widetilde{H}_{\rm BHR}\mathcal{T}_{\alpha}(v) =-\frac{1}{4N}
\sum_{\sigma\in S_4} \sum_{\rho_1,\rho_2} f(\rho_1,\rho_2)
\mathcal{T}_{\rho_1\bar{\alpha}_{\sigma}\rho_2}
	\left((h_{34}\Pi_{\sigma}v)\otimes\mathbbm{1}_N\right)\,.
\end{equation}
With this normalisation, the one-loop mixing operator $\widetilde H_{\rm BHR}$ corresponds to $2H_{\rm int}$ in the SMT formulation.
Here $\bar{\alpha}_{\sigma}$ is the extension of $\sigma\alpha \sigma^{-1}$ to $S_5$, leaving the fifth slot fixed.
The fifth slot is occupied by the identity matrix, and the nonvanishing colour connection coefficients are given by
\begin{equation}
	\begin{array}{c|cc}
		&\rho_2=(45)&\rho_2=(35)\\ \hline
		\rho_1=(34)&1&0\\
		\rho_1=(35)&-1&0\\
		\rho_1=(45)&0&-1
	\end{array}
	\qquad
	f((45),(34))=1\,.
\end{equation}
The graded permutation $\Pi_\sigma$ accounts for the Grassmann signs arising from the permutation of the elementary letters.

Using \eqref{eq:BHR-mixing-action}, we independently determine the finite $N$ correction to the Virasoro seed.
Writing the one-loop mixing operator as leading $H_0$ and $1/N$ subleading $H_1$, we look for a protected operator of the form
\begin{equation}
\mathcal{O}_4^{\rm BHR} =\mathcal{P}_{-2}^{\,2} +\frac{1}{N} \Delta_4^{\rm BHR}\,,
\end{equation}
where the correction $\Delta_4^{\rm BHR}$ consists entirely of single trace operators.
The one-loop protection condition similarly reduces to
\begin{equation}
H_0\Delta_4^{\rm BHR}=-H_1\mathcal{P}_{-2}^{\,2}\,, \qquad
H_1\Delta_4^{\rm BHR}=0\,.
\end{equation}
Solving these equations in the trace basis, we obtain
\begin{equation} 	\label{eq:BHR-SMT-agreement}
	\Delta_4^{\rm BHR}=\Delta_4\,,
\end{equation}
where $\Delta_4$ is the single trace correction determined from the SMT Hamiltonian in \eqref{eq:virasoro-seed-completion}.
The agreement holds for all the scalar, fermionic and mixed contributions.

We have thus reproduced the ground state $\ket{Y_4}$ independently using the one-loop mixing operator in the BHR construction \cite{Brown:2007xh,Brown:2008ij}.
This provides an explicit consistency check between the Hamiltonian formulation of SMT in the state picture and the representation theoretic construction in the operator picture.

\section{Conclusion}\label{sec:conclusion}

In this work, we have constructed an explicit realisation of the Virasoro algebra in terms of the elementary matrix oscillators of the PSU$(1,1|2)$ SMT.
Starting from the global SU$(1,1)$ symmetry of the theory, we have shown how its generators can be extended to an infinite dimensional algebra by incorporating both number preserving and pair creation and annihilation
operators.
This construction establishes a direct connection between SMT in the state picture and the chiral algebra of $\mathcal{N}=4$ SYM in the operator picture.

We have further investigated how the Virasoro algebra can be used to construct and organise the ground states of the interacting SMT Hamiltonian.
Although the full Virasoro algebra is not a symmetry of the interacting Hamiltonian, Virasoro descendants can provide seeds for the construction of protected states.
By analysing the four letter singlet sector at level $4$, we have shown explicitly how a planar Virasoro seed can be completed into a protected state at finite $N$ through single trace corrections.
We have also identified the Virasoro properties of the remaining ground states in terms of descendants of a protected primary and quasiprimary composites.
The finite $N$ completion of the Virasoro seed has been independently reproduced using the BHR construction \cite{Brown:2007xh,Brown:2008ij}.
These results suggest that the Virasoro algebra can serve as an organising principle for the protected spectrum of SMT.

A natural extension of the present work is to investigate the protected spectrum at higher Virasoro levels, starting with level $6$.
At this level, the action of multiple Virasoro generators on the vacuum gives rise to a richer structure of states with different numbers of letters and trace structures.
It would be interesting to investigate systematically whether the Virasoro algebra can be used to identify planar ground states and whether their finite $N$ corrections can be determined through the interacting Hamiltonian.
Such an analysis may provide a systematic approach to constructing protected states at higher levels without enumerating the entire Hilbert space.

Another interesting direction is to investigate the role of the Virasoro algebra in organising the excited states of SMT. 
An analogy can be drawn with the $T\bar{T}$ deformation of two dimensional conformal field theories, where conformal symmetry is broken by an irrelevant deformation, yet the deformed spectrum can be determined
from the data of the undeformed theory.
See \cite{Jiang:2019epa} for a review.
Although the excited states of SMT do not satisfy the Schur shortening conditions, it would be interesting to explore whether their spectrum retains certain algebraic structures inherited from the Virasoro organisation of the protected ground states.

A further direction is to extend the present analysis to the SU$(1,2)$ type SMTs, in particular the SU$(1,2|2)$ subsector \cite{Baiguera:2020mgk}.
A field theory formulation analogous to that of the SU$(1,1)$ type SMTs remains to be developed, and it is unclear whether the effective fields should admit a description in terms of ghost systems.
One way to assess whether an analogous construction is possible is to seek an infinite dimensional extension of the global symmetry algebra in terms of the elementary matrix oscillators.
This raises the question of whether the resulting extended algebra based on the finite non-relativistic symmetry is related to known extensions of the Virasoro algebra, such as $\mathcal{W}_3$ \cite{Campoleoni:2010zq,Henneaux:2010xg, Gary:2014mca, Lei:2015ika} or
$\mathcal{W}_3^{(2)}$ \cite{Ammon:2011nk,Lei:2025zal}, or whether a different algebraic structure emerges from the SMT letters.

Finally, the emergence of the Virasoro algebra in SMT raises the question of its holographic interpretation.
The gravity description of SMT has been explored in terms of non-relativistic strings propagating in non-Lorentzian geometries related to Newton-Cartan geometry \cite{Harmark:2017rpg, Harmark:2018cdl, Harmark:2020vll}.
More recently, the relation between SMT and non-Lorentzian regimes of supergravity has been investigated in \cite{Baiguera:2026npe} based on the early work \cite{Harmark:2016cjq}.
On the other hand, a holographic description of the protected chiral algebra of $\mathcal{N}=4$ SYM in terms of Chern-Simons theory on AdS$_3$ was proposed in \cite{Bonetti:2016nma}.
It remains to be understood how these two approaches to holography are related.
In particular, one may ask whether a version of the AdS$_3$/CFT$_2$ correspondence (see \cite{Kraus:2006wn} for a review)  is embedded within the holographic description of the PSU$(1,1|2)$ subsector, and whether the non-relativistic nature
of SMT can provide a framework for extending this correspondence beyond the protected sector.

%%%%%%%%%%%%%%%%%%%%%%%%%%%%%%%%%
\section*{Acknowledgements}

We thank Yunfeng Jiang, Sanjaye Ramgoolam, Balt van Rees for useful discussions.
Y.L. also thank Stefano Baiguera and Troels Harmark especially for communications in developing ideas and collaborations at the very early stage of this project. 
Y.L. is supported by National Natural Science Foundation of China (NSFC) No.12305081, 12675089 and the international collaboration grant between NSFC and Royal Society No.W2421035.
Q.W. is supported by 2024SCTUZZ05 — Special Funding of Sichuan Tourism University.
ChatGPT-6.2 Astra and Mathematica were used to check some of the computations.
We take responsibility for the arguments and the final text.

\appendix

\section{Virasoro algebra from the matrix oscillators} \label{append:Virasoro}

In this appendix, we provide an explicit computation to show that the bosonic generators in \eqref{eq:scalar-Virasoro-boson} satisfy the Virasoro algebra with central charge $c_{\rm B}=-(N^2-1)$.
The corresponding computation for the fermionic generators in \eqref{eq:fermion-Virasoro-fermion} proceeds in a similar manner and will not be presented here.
We use the canonical commutation relations of the scalar matrix oscillators,
\begin{equation}
	[(\Phi_n^{a})^i_j,(\Phi^{b\dagger}_{m})^k_l] =  \delta_{nm} \delta^{ab} \left( \delta^i_l \delta^k_j - \frac{1}{N} \delta_j^i \delta^k_l\right) \,.
\end{equation}

We consider two cases separately, according to whether the two Virasoro modes have the same or opposite signs.
We first consider the commutators between two positive Virasoro modes.
Using the decomposition $\mathcal{L}_n=\mathcal{K}_n+\mathcal{P}_n$ introduced in \eqref{eq:split-general}, the commutator consists of four contributions.
We obtain
\begin{align}
	\begin{split}
[\mathcal{K}_n,\mathcal{K}_m] &= (n-m) \mathcal{K}_{n+m} , \qquad [\mathcal{P}_m,\mathcal{P}_n]=0 \,,\\
[\mathcal{K}_n,\mathcal{P}_m] &= \sum_{l=n}^{n+m-1} \left(l+\frac{1-n}{2}\right) \left(\frac{m-1}{2} -l+n \right) \text{tr} (\Phi^1_l \Phi^2_{n+m-1-l}) \\
& \quad + \sum_{l=0}^{m-1} \left(m-l+\frac{n-1}{2}\right) \left(\frac{m-1}{2}-l\right) \text{tr} (\Phi^2_{n+m-1-l} \Phi^1_l) \,,  \\
[\mathcal{P}_n,\mathcal{K}_m] &= - \sum_{l=m}^{n+m-1} \left( \frac{n-1}{2}+m-l\right) \left(l+ \frac{1-m}{2} \right) \text{tr} (\Phi_l^1 \Phi_{n+m-1-l}^2) \\
& \quad - \sum_{l=0}^{n-1} \left(\frac{n-1}{2} -l \right) \left(n-l + \frac{m-1}{2}\right) \text{tr} (\Phi_l^1 \Phi_{n+m-1-l}^2) \,.
	\end{split}
\end{align}
We observe that the first sum in $[\mathcal{K}_n,\mathcal{P}_m]$ and the second sum in $[\mathcal{P}_n,\mathcal{K}_m]$ have identical summands
and complementary summation ranges.
The same observation applies to the remaining two sums.
Combining these contributions, we obtain
\begin{align}
	\begin{split}
[\mathcal{K}_n,\mathcal{P}_m] +[\mathcal{P}_n,\mathcal{K}_m]
&=(n-m)\sum_{l=0}^{n+m-1} \left(l-\frac{n+m-1}{2}\right)
\text{tr}(\Phi_l^1\Phi_{n+m-1-l}^2)\\
&=(n-m)\mathcal{P}_{n+m}\,.
	\end{split}
\end{align}
Combining the number preserving and pair annihilation contributions, we thus find
\begin{equation}
[\mL_n,\mL_m] = (n-m) \mL_{n+m} \,.
\end{equation}
The corresponding commutators between two negative modes follow by Hermitian conjugation of the individual contributions, taking into account the relations
\begin{equation}
\mathcal{K}_{-n}=\mathcal{K}_n^\dagger\,, \qquad
\mathcal{P}_{-n}=-\mathcal{P}_n^\dagger\,.
\end{equation}

The commutators between modes of opposite signs are more involved.
Let us consider $[\mathcal{L}_n,\mathcal{L}_{-m}]$ with $n\geq m>0$.
As in the previous case, the commutator consists of four contributions.
The first contribution involves only the number preserving terms and is given by
\begin{align}\label{eq:KK-nmoppo-Vira}
	\begin{split}
[\mathcal{K}_{n},\mathcal{K}_{-m}] &=  \sum_{k=0}^{m-1} \left( k+\frac{n+1}{2}\right) \left(n+k+\frac{1-m}{2}\right) \text{tr}  \left(\Phi^{A\dagger}_k \Phi^A_{n+k-m} \right) \\
&+ \sum_{k=m}^\infty (m+n) \left(k+\frac{n+1-m}{2}\right)  \text{tr}  \left(\Phi^{A\dagger}_k \Phi^A_{n+k-m} \right) \,.
	\end{split}
\end{align}
where summation over the repeated scalar species index $A=1,2$ is understood.
The summands in the two ranges have different coefficients and hence cannot be combined into a single sum proportional to $\mathcal{K}_{n-m}$.

The second contribution is
\begin{align}
	\begin{split}
[\mathcal{K}_n,\mathcal{P}_{-m}] &= \sum_{k=0}^\infty \sum_{l=0}^{m-1} \left(k+\frac{n+1}{2}\right) \left(\frac{m-1}{2}- l \right) \left[ 
\text{tr} \left(\Phi_k^{1\dagger} \Phi_{m-1-l}^{2\dagger} \right)  \delta_l^{n+k}
\right. \\
& \quad \left. + \text{tr} \left(\Phi_k^{2\dagger} \Phi_l^{1\dagger} \right) \delta_{n+k}^{m-1-l} \right] \,.
	\end{split}
\end{align}
This contribution vanishes identically.
Indeed, the summation ranges imply
\begin{equation}
 l\leq m-1<n\leq n+k\,, \qquad m-1-l\leq m-1<n\leq n+k\,.
\end{equation}
Neither of the conditions imposed by the Kronecker deltas
can be satisfied, and therefore $[\mathcal{K}_n,\mathcal{P}_{-m}]=0$.

The third contribution is
\begin{align}
\begin{split}
[\mathcal{P}_{n},\mathcal{K}_{-m}] &= \sum_{l=0}^\infty \sum_{k=0}^{n-1} \left(\frac{n-1}{2} -k \right) \left( l+ \frac{m+1}{2}\right) \\
& \quad \times \left(
-\text{tr} (\Phi_l^1 \Phi_{n-1-k}^2) \delta_k^{m+l} - \text{tr} (\Phi_l^2 \Phi_k^1) \delta_{m+l}^{n-1-k}
\right) \,.
\end{split}
	\end{align}
Unlike the previous contribution, the constraints imposed by the Kronecker deltas can now be satisfied.
Since $l\geq 0$, the first Kronecker delta restricts the summation range to
\begin{equation}
	m\le m+l =k\le n-1 \,,
\end{equation}
while the second term is restricted to  $0\le k \le n-m-1$. 
Performing the summation over $l$, we obtain
\begin{eqnarray}
[\mathcal{P}_{n},\mathcal{K}_{-m}] &=& -\sum_{k=m}^{n-1} \left( \frac{n-1}{2} -k\right) \left(k+\frac{1-m}{2}\right) \text{tr} \left( \Phi^1_{k-m} \Phi^2_{n-1-k}\right) \\ \nonumber
&& \quad - \sum_{k=0}^{n-m-1} \left( \frac{n-1}{2} -k \right) \left(n - \frac{m+1}{2}-k\right) \text{tr} \left(\Phi^2_{n-m-1-k} \Phi^1_k \right) \\ \nonumber
&& =\sum_{k=0}^{n-m-1} (n+m) \left( k+\frac{m-n+1}{2}\right) \text{tr} \left( \Phi^1_k \Phi^2_{n-m-1-k}\right) =(n+m)\mathcal{P}_{n-m}\,.
\end{eqnarray}
In the last two lines, we have shifted the summation index in the first sum so that both sums have the same range.
For $n=m$, both sums are empty, consistently with $\mathcal{P}_0=0$.

The last contribution $[\mathcal{P}_n,\mathcal{P}_{-m}]$ involves contractions between two creation and two annihilation operators.
In addition to the number preserving terms arising from single contractions, the double contractions give rise to the central extension of the Virasoro algebra.
Writing the resulting expression in normal ordered form, we acquire
\begin{align}\label{eq:fourthterm-Vira-PP}
	\begin{split}
[\mathcal{P}_{n},\mathcal{P}_{-m}] &= -\sum_{k=0}^{n-1} \sum_{l=0}^{m-1} \left(\frac{n-1}{2} -k \right)  \left(\frac{m-1}{2} -l \right) \left[ 
\delta_{kl} \text{tr} \left( \Phi^{2\dagger}_{m-1-l} \Phi^2_{n-1-k}    \right) \right. \\ & \quad + \left. 
\delta_{n-k}^{m-l} \text{tr} \left(\Phi^{1\dagger}_l \Phi^1_k  \right) + \delta_k^l \delta_{m-l}^{n-k} \left( \delta_d^a \delta_b^c - \frac{1}{N} \delta^{a}_b \delta^c_d\right)  \left( \delta^d_a \delta^b_c - \frac{1}{N} \delta_{a}^b \delta_c^d\right) \right] \\
&= -\sum_{k=0}^{m-1} \left(\frac{n+1}{2}-m+k \right) \left(k-\frac{m-1}{2} \right) \text{tr} \left( \Phi^{A\dagger}_k \Phi^A_{n-m+k}\right) \\
& \quad - \sum_{k=0}^{n-1} \left( \frac{n-1}{2}-k\right)^2 (N^2-1) \delta_{nm} 
	\end{split}
\end{align}

The factor $N^2-1$ in the last term arises from the contraction of the two SU$(N)$ colour projectors.
The summation over $k$ yields
\begin{equation}
	-\frac{N^2-1}{12}(n^3-n)\delta_{nm}\,.
\end{equation}

Furthermore, the number preserving contribution in \eqref{eq:fourthterm-Vira-PP} precisely compensates for the difference between the coefficients in the two summation ranges of \eqref{eq:KK-nmoppo-Vira}.
Combining these two commutators, we obtain
\begin{equation}
[\mathcal{K}_n,\mathcal{K}_{-m}] +[\mathcal{P}_n,\mathcal{P}_{-m}]
=(n+m)\mathcal{K}_{n-m} -\frac{N^2-1}{12}(n^3-n)\delta_{nm}\,.
\end{equation}
Adding all four contributions, we therefore arrive at
\begin{equation}
[\mathcal{L}_n,\mathcal{L}_{-m}] =(n+m)\mathcal{L}_{n-m}
-\frac{N^2-1}{12}(n^3-n)\delta_{nm}\,, \qquad n\geq m>0\,.
\end{equation}
We have thus recovered the Virasoro algebra with central charge $c_{\rm B}=-(N^2-1)$ directly from the canonical algebra of the SMT matrix oscillators.

\section{Hamiltonian of SMT: two representations}\label{append:H}
In this appendix, we collect two classical representations of the interacting Hamiltonian of the PSU$(1,1|2)$ SMT.
The two representations of Hamiltonian of PSU$(1,1|2)$ have different advantages. 
The one from \cite{Baiguera:2021hky} is manifest in SU$(2)$ automorphism: 
\begin{equation} \label{eq:final_result_sphere_reduction}
	\begin{aligned}
		H_{\rm int} & =  \frac{1}{2N} \sum_{l=1}^{\infty}  \frac{1}{l} \text{tr} \left( \mathbf{Q}_l^{\dagger} \, \mathbf{Q}_l  \right)
		+ \frac{1}{2N} \sum_{l = 0}^{\infty} \text{tr} ( F^{ab\dagger}_l F^{ab}_l ) \\
		& +	\frac{1}{2N} \sum_{l,m,n=0}^{\infty} \frac{1}{m+n+l+1}\text{tr}([\Phi^a_{m+l},\Phi^b_{n}][\Phi^{b\dagger}_{n+l},\Phi^{a\dagger}_{m}]) \\
		& +  \frac{1}{2N} \sum_{l=0}^{\infty} \sum_{m,n=0}^{\infty} \frac{\sqrt{(m+1)(n+1)}}{\sqrt{(m+l+1)(n+l+1)}} 
		\frac{ \text{tr}\left(  \epsilon^{ac}  \epsilon^{bd} \lbrace \psi^{a\dagger}_m , \psi^b_{m+l} \rbrace \lbrace \psi^{c\dagger}_{n+l} , \psi^d_n \rbrace \right)  }{m+n+l+2}
		\\
		& -\frac{1}{2N} \sum_{m,n,l= 0}^{\infty} \sqrt{\frac{m +1}{n + l+1}} 
		\frac{ \epsilon_{ac}\epsilon_{bd}\text{tr} \left( [\psi^{a\dagger}_{m} , \Phi^b_{m+ l + 1}] [\psi^{c\dagger}_{n+ l} , \Phi^d_{n} ] \right) }{m+n+ l +2}  \\
		& +\frac{1}{2N} \sum_{m,n,l=0}^{\infty} \sqrt{\frac{m+1}{n+ l+1}}  
		\frac{ \epsilon_{ac}\epsilon_{bd} \text{tr}\left( [\Phi^{a\dagger}_{m+ l + 1} , \psi^b_{m}] [\Phi^{c\dagger}_{n} , \psi^d_{n+l} ] \right) }{m+n+ l+2} + H_B \, ,
	\end{aligned} 
\end{equation}
where we defined the blocks
\begin{equation} \label{eq:Q_F_blocks_psu112}
	\begin{aligned}
& \mathbf{Q}_l \equiv  \sum_{n=0}^{\infty} \sum_{a=1,2} \left(  [\Phi^{a\dagger}_n , \Phi^a_{n+l}] +  \frac{\sqrt{n+1}}{\sqrt{n+l+1}}  \lbrace \psi^{a\dagger}_n , \psi^a_{n+l} \rbrace \right) \, , & \\ 
& F^{ab}_l \equiv \sum_{m=0}^\infty \frac{ [\psi^a_{m+l},\Phi^{b \dagger}_m] }{\sqrt{m+l+1}} \, . &
	\end{aligned}
\end{equation}
The boundary term $H_B$ is given by
\begin{align}\label{eq:boundary-Hamiltonian}
	\begin{split}
	H_B &=-\frac{1}{4N}\sum_{m,n=0}^{\infty} \frac{1}{m+n+1}
\text{tr}\left( [\Phi_m^a,\Phi_n^b][\Phi_n^{b\dagger},\Phi_m^{a\dagger}]
\right) \\
&\quad-\frac{1}{4N}\sum_{m,n=0}^{\infty} \frac{\epsilon^{ac} \epsilon^{bd}}{m+n+2} \text{tr}\left( \{\psi_m^{a\dagger},\psi_m^b\}
\{\psi_n^{c\dagger},\psi_n^d\} \right)\,.
	\end{split}
\end{align}
The boundary term ensures that the $l=0$ contributions to the quartic scalar and fermionic terms in \eqref{eq:final_result_sphere_reduction}
are counted only once.

The second formulation of the interacting Hamiltonian is obtained by restricting the PSU$(1,2|3)$ SMT Hamiltonian constructed in \cite{Baiguera:2022pll} to the PSU$(1,1|2)$ subsector.
In this formulation, the Hamiltonian is decomposed into D-terms and F-terms,
\begin{align}\label{eq:Hamiltonian-DF}
	\begin{split}
H_{\rm int}&=H_D+H_F\,,\\
H_D&=\frac{1}{2N}\sum_{l=0}^{\infty}\text{tr}\left(
(\mathcal{B}_0)_l^\dagger(\mathcal{B}_0)_l +\sum_{a=1}^2
(\mathcal{B}_1^a)_l^\dagger(\mathcal{B}_1^a)_l
+(\mathcal{B}_2)_l^\dagger(\mathcal{B}_2)_l \right)\,,\\
H_F&=\frac{1}{2N} \sum_{l=0}^{\infty}\text{tr}\left(
(\mathcal{F}_0)_l^\dagger(\mathcal{F}_0)_l +\sum_{a=1}^2
(\mathcal{F}_1^a)_l^\dagger(\mathcal{F}_1^a)_l
+(\mathcal{F}_2)_l^\dagger(\mathcal{F}_2)_l \right)\,.
	\end{split}
\end{align}
In the notation of \cite{Baiguera:2022pll}, the fermionic letters used in the present work are related to those of the PSU$(1,2|3)$ SMT by
\begin{equation}
	\psi_n^1=\chi_{n+1,0}\,, \qquad \psi_n^2=-(\zeta_3)_{n,0}\,.
\end{equation}

The D-term blocks are given by
\begin{align}\label{eq:D-term-blocks}
	\begin{split}
(\mathcal{B}_0)_l &=\frac{1}{\sqrt{l+1}}
\sum_{k=0}^{\infty} \Bigg( \sum_{a=1}^2
[\Phi_k^{a\dagger},\Phi_{k+l+1}^a]\\
&\qquad+\sqrt{\frac{k+l+2}{k+1}} \{\psi_k^{1\dagger},\psi_{k+l+1}^1\}
+ \sqrt{\frac{k+1}{k+l+2}} \{\psi_k^{2\dagger},\psi_{k+l+1}^2\}
\Bigg)\,,\\
(\mathcal{B}_1^a)_l &=\sum_{k=0}^{\infty}
\left( \frac{\epsilon^{ab}}{\sqrt{k+l+1}} [\psi_{k+l}^2,\Phi_k^{b\dagger}]
+\frac{1}{\sqrt{k+1}} [\Phi_{k+l+1}^a,\psi_k^{1\dagger}] \right)\,,\\
(\mathcal{B}_2)_l &=-\sum_{k=0}^{\infty} \sqrt{\frac{l+1}{(k+1)(k+l+2)}}
\{\psi_{k+l+1}^2,\psi_k^{1\dagger}\}\,.
	\end{split}
\end{align}
The F-term blocks are given by
\begin{align}\label{eq:F-term-blocks}
	\begin{split}
(\mathcal{F}_0)_l &=\frac{1}{2}\sum_{k=0}^{l}
\sqrt{\frac{l+2}{(k+1)(l-k+1)}} \{\psi_{l-k}^1,\psi_k^1\}\,,\\
(\mathcal{F}_1^a)_l &=\sum_{k=0}^{l} \frac{1}{\sqrt{k+1}}
[\Phi_{l-k}^a,\psi_k^1]\,,\\
(\mathcal{F}_2)_l &=-\frac{1}{\sqrt{l+1}} \sum_{k=0}^{l}
[\Phi_k^1,\Phi_{l-k}^2]-\sum_{k=0}^{l-1} \sqrt{\frac{l-k}{(k+1)(l+1)}}
\{\psi_{l-k-1}^2,\psi_k^1\}\,.
	\end{split}
\end{align}
The two sets of blocks in \eqref{eq:D-term-blocks} and \eqref{eq:F-term-blocks} separately form $\mathcal{N}=2$ hypermultiplets under the action of the global symmetry algebra.

When acting on the SMT states, the first representation is used with the original ordering of the $\mathbf{Q}_l^\dagger \mathbf{Q}_l$ terms and the symmetric average of the original and normal ordered expressions of the $(F_l^{ab})^\dagger F_l^{ab}$ terms. 
The remaining quartic terms are normal ordered.

\section{Details of level $4$ SMT}
\subsection{Basis of four letter singlet states at level $4$}
\label{appendix:21basis}

In this appendix, we provide an explicit basis for the four letter singlet subspace counted in Section \ref{sssec:counting}.
The $21$ basis states consist of $10$ pure scalar states, $2$ pure fermionic states and $9$ mixed scalar and fermionic states.
Among them, $13$ are single trace states and $8$ are double trace states.

We denote the corresponding creation operators by $s$, $f$ and $m$ for the scalar, fermionic and mixed sectors, respectively.
The superscripts $(4)$ and $(2,2)$ specify their trace structures.
The corresponding states are obtained by acting with these operators on the SMT vacuum $\ket{\Omega}$.
 
\subsection*{Pure scalar states}
The pure scalar sector contains four scalar letters with a total of two derivatives.
The six single trace operators are given by
\begin{align}
	\begin{split}
s_1^{(4)} &= \text{tr} \Big(\Phi_0^{1\dagger} [\Phi_0^{2\dagger},\Phi_0^{1\dagger}] \Phi_2^{2\dagger} \Big) + \text{tr} \Big(\Phi_0^{1\dagger} [\Phi_0^{2\dagger},\Phi_2^{1\dagger}] \Phi_0^{2\dagger} \Big) \\
s_2^{(4)} &= \text{tr} \left(
\Phi_0^{1\dagger} \Phi_0^{1\dagger} [\Phi_2^{2\dagger}, \Phi_0^{2\dagger}]
\right) + \text{tr} \left(
[\Phi_2^{1\dagger}, \Phi_0^{1\dagger}] \Phi_0^{2\dagger} \Phi_0^{2\dagger}
\right) \\
s_3^{(4)} &= \text{tr} \left( [\Phi_0^{1\dagger}, \Phi_0^{2\dagger}]
[\Phi_1^{1\dagger}, \Phi_1^{2\dagger}] \right) \\
s_4^{(4)} &=\text{tr}\left( [\Phi_0^{1\dagger}, \Phi_1^{2\dagger}] \Phi_0^{2\dagger} \Phi_1^{1\dagger} \right) +  \text{tr}\left(\Phi_1^{2\dagger} \Phi_0^{1\dagger}  [\Phi_0^{2\dagger}, \Phi_1^{1\dagger}] \right) \\
s_5^{(4)} &=  \text{tr}\left(\Phi_0^{1\dagger} \Phi_0^{1\dagger} \Phi_1^{2\dagger} \Phi_1^{2\dagger} \right) - \text{tr}\left(
\Phi_0^{1\dagger} \Phi_1^{1\dagger} \Phi_1^{2\dagger} \Phi_0^{2\dagger}
\right) - \text{tr}\left( \Phi_0^{1\dagger} \Phi_0^{2\dagger} \Phi_1^{2\dagger} \Phi_1^{1\dagger} \right) \\
&+\text{tr}\left( \Phi_1^{1\dagger} \Phi_1^{1\dagger} \Phi_0^{2\dagger} \Phi_0^{2\dagger} \right) \\
s_6^{(4)} &=  \text{tr}\left( \Phi_0^{1\dagger} \Phi_1^{2\dagger} \Phi_0^{1\dagger} \Phi_1^{2\dagger} \right) + \text{tr}\left(
\Phi_1^{1\dagger} \Phi_0^{2\dagger} \Phi_1^{1\dagger} \Phi_0^{2\dagger} 
\right)  - 2\, \text{tr} \left( \Phi_0^{1\dagger} \Phi_1^{1\dagger} \Phi_0^{2\dagger} \Phi_1^{2\dagger} \right)
	\end{split}
\end{align}
The remaining four pure scalar states are generated by the double trace operators
\begin{align}
	\begin{split}
s_1^{(2,2)} &= - \text{tr} \left(\Phi_0^{1\dagger} \Phi_0^{1\dagger} \right)   \text{tr} \left(\Phi_0^{2\dagger} \Phi_2^{2\dagger} \right)  - \text{tr} \left(\Phi_0^{1\dagger} \Phi_2^{1\dagger} \right)   \text{tr} \left(\Phi_0^{2\dagger} \Phi_0^{2\dagger} \right) \\
&+ \text{tr} \left(\Phi_0^{1\dagger} \Phi_0^{2\dagger} \right)   \text{tr} \left(\Phi_0^{1\dagger} \Phi_2^{2\dagger} \right)  + \text{tr} \left(\Phi_0^{1\dagger} \Phi_0^{2\dagger} \right)   \text{tr} \left(\Phi_2^{1\dagger} \Phi_0^{2\dagger} \right) \\ 
s_2^{(2,2)} &= - \text{tr} \left(\Phi_0^{1\dagger} \Phi_1^{1\dagger} \right)   \text{tr} \left(\Phi_0^{2\dagger} \Phi_1^{2\dagger} \right)  + \text{tr} \left(\Phi_0^{1\dagger} \Phi_1^{2\dagger} \right)   \text{tr} \left(\Phi_1^{1\dagger} \Phi_0^{2\dagger} \right) \\ 
s_3^{(2,2)} &=  \text{tr} \left(\Phi_0^{1\dagger} \Phi_0^{1\dagger} \right)   \text{tr} \left(\Phi_1^{2\dagger} \Phi_1^{2\dagger} \right)  + \text{tr} \left(\Phi_1^{1\dagger} \Phi_1^{1\dagger} \right)   \text{tr} \left(\Phi_0^{2\dagger} \Phi_0^{2\dagger} \right) \\
& -2\, \text{tr} \left(\Phi_0^{1\dagger} \Phi_0^{2\dagger} \right)   \text{tr} \left(\Phi_1^{1\dagger} \Phi_1^{2\dagger} \right)   \\
s_4^{(2,2)} &=  \text{tr} \left(\Phi_0^{1\dagger} \Phi_1^{2\dagger} \right)   \text{tr} \left(\Phi_0^{1\dagger} \Phi_1^{2\dagger} \right)  + \text{tr} \left(\Phi_1^{1\dagger} \Phi_0^{2\dagger} \right)   \text{tr} \left(\Phi_1^{1\dagger} \Phi_0^{2\dagger} \right) \\
& -2\, \text{tr} \left(\Phi_0^{1\dagger} \Phi_1^{1\dagger} \right)   \text{tr} \left(\Phi_0^{2\dagger} \Phi_1^{2\dagger} \right)
	\end{split}
\end{align}
These operators are constructed by coupling two scalar bilinears into an overall SU$(2)_R$ singlet.

%%%%%%%%%%%%%%%%%%%%%%%%%%%%%%%%%%
\subsection*{Pure fermion states}

The states containing four fermionic letters at level $4$ admit no derivatives.
The two independent singlet operators are given by
\begin{align}
	\begin{split}
f^{(4)} =  \text{tr}  \left(\psi_0^{1\dagger} \psi_0^{1\dagger}\psi_0^{2\dagger}\psi_0^{2\dagger} \right)\,, \qquad 
f^{(2,2)} =  \text{tr}  \left(\psi_0^{1\dagger}  \psi_0^{2\dagger}\right)  \text{tr}  \left(\psi_0^{1\dagger}  \psi_0^{2\dagger}\right) \,.
	\end{split}
\end{align}

\subsection*{Mixed scalar-fermion states}
The mixed sector contains two scalar and two fermionic letters with a total of one derivative.
The six single trace singlet operators are given by
\begin{align}\label{eq:mixed-single-trace}
	\begin{split}
m_1^{(4)} &=  \text{tr} \left([\Phi_0^{1\dagger}, \Phi_0^{2\dagger}]  \psi_0^{2\dagger} \psi_1^{1\dagger}\right)    -  \text{tr} \left([\Phi_0^{1\dagger}, \Phi_0^{2\dagger}]  \psi_0^{1\dagger} \psi_1^{2\dagger}\right) \\
m_2^{(4)} &=  \text{tr} \left([\Phi_0^{1\dagger}, \Phi_0^{2\dagger}]  \psi_1^{2\dagger} \psi_0^{1\dagger}\right)   -  \text{tr} \left([\Phi_0^{1\dagger}, \Phi_0^{2\dagger}]  \psi_1^{1\dagger} \psi_0^{2\dagger}\right) \\
m_3^{(4)} &= \epsilon_{ab} \, \text{tr} \left( \Phi_0^{1\dagger} \psi_1^{a\dagger} \Phi_0^{2\dagger} \psi_0^{b\dagger}-
\Phi_0^{1\dagger} \psi_0^{a\dagger} \Phi_0^{2\dagger} \psi_1^{b\dagger} 
\right)  \\
m_4^{(4)} &= - \text{tr} \left( \Phi_1^{2\dagger} \Phi_0^{1\dagger} [\psi_0^{1\dagger}, \psi_0^{2\dagger}]\right)  -\text{tr} \left( \Phi_1^{1\dagger} \Phi_0^{2\dagger} [\psi_0^{2\dagger}, \psi_0^{1\dagger}]\right) \\
m_5^{(4)} &= \epsilon_{ab} \, \text{tr} \left( \Phi^{1\dagger}_1 \psi_0^{a\dagger} \Phi_0^{2\dagger}  \psi_0^{b\dagger} -\Phi_0^{1\dagger} \psi_0^{a\dagger} \Phi_1^{2\dagger} \psi_0^{b\dagger} 
\right) \\
m_6^{(4)} &= \text{tr}  \left(\left( \Phi^{2\dagger}_0 \Phi^{1\dagger}_1- \Phi^{1\dagger}_0 \Phi^{2\dagger}_1  \right) [\psi^{1\dagger}_0,\psi^{2\dagger}_0] \right) \,.
	\end{split}
\end{align}
The remaining three singlets are generated by the double trace operators
\begin{align}
	\begin{split}
m_1^{(2,2)} &= \epsilon_{ab} \left[\text{tr}(\Phi^{1\dagger}_0 \psi_1^{a\dagger}) \,  \text{tr}(\Phi^{2\dagger}_0 \psi_0^{b\dagger})- \text{tr}(\Phi^{1\dagger}_0 \psi_0^{a\dagger})  \, \text{tr}(\Phi^{2\dagger}_0 \psi_1^{b\dagger})   \right]  \\
m_2^{(2,2)} &=\text{tr} \left(\Phi^{1\dagger}_0\Phi^{2\dagger}_1  - \Phi^{1\dagger}_1 \Phi^{2\dagger}_0 \right)  \text{tr} (\psi_0^{1\dagger} \psi_0^{2\dagger}) \\
m_3^{(2,2)} &= \epsilon_{ab} \left[\text{tr} (\Phi_1^{1\dagger} \psi_0^{a\dagger}) \, \text{tr} (\Phi_0^{2\dagger} \psi_0^{b\dagger})- \text{tr} (\Phi_0^{1\dagger} \psi_0^{a\dagger}) \, \text{tr} (\Phi_1^{2\dagger} \psi_0^{b\dagger}) \right] \,.
	\end{split}
\end{align}
Note that the commutators between fermionic creation operators in \eqref{eq:mixed-single-trace} are ordinary matrix commutators. 
They arise from the antisymmetric contraction of the SU$(2)_A$ indices,
\begin{equation}
	[\psi_0^{1\dagger},\psi_0^{2\dagger}]
	=\epsilon_{ab}\psi_0^{a\dagger}\psi_0^{b\dagger}\,,
\end{equation}
which selects the singlet representation.

\subsection{Explicit form of Hamiltonian matrices} \label{append:Hmatrix}

In this appendix, we collect the explicit expressions of the matrices $A$, $B$, $C$ and $E$ introduced in Section \ref{sssec:groundstate}.
The ordering of the single and double trace basis states is specified in \eqref{eq:level-four-basis-notation}.
The matrices $A$ and $B$ describe the planar contributions, while $C$ and $E$ describe the trace joining and splitting contributions, respectively.
The first index of each matrix labels the output state, whereas the second labels the input state.

The single trace planar block is given by
\begingroup
\setcounter{MaxMatrixCols}{13}
\setlength{\arraycolsep}{2.5pt}
\begin{equation}
	\label{eq:matrix-A}
	A=\frac{1}{12}
	\begin{pmatrix}
		42 & 0 & -4 & 0 & 4 & 0 & 2\sqrt{2} & -2\sqrt{2} & 0 & 0 & 0 & 0 & 0 \\
		-6 & 30 & 2 & 0 & -2 & 0 & -4\sqrt{2} & -2\sqrt{2} & 0 & 0 & 0 & 0 & 0 \\
		-6 & 0 & 46 & 0 & 2 & -6 & -2\sqrt{2} & 2\sqrt{2} & 0 & -6 & 0 & -6 & 0 \\
		0 & 0 & 6 & 30 & 6 & -12 & 0 & 0 & 0 & 0 & 0 & -12 & 0 \\
		6 & 0 & -6 & 0 & 30 & -6 & 0 & 0 & 0 & 6 & 0 & 6 & 0 \\
		0 & 0 & -6 & 0 & -6 & 42 & 0 & 0 & 0 & 6 & 0 & 6 & 0 \\
		0 & -3\sqrt{2} & -2\sqrt{2} & 0 & -\sqrt{2} & 0 & 38 & -5 & -3 & 3\sqrt{2} & 3\sqrt{2} & 0 & 0 \\
		-3\sqrt{2} & -3\sqrt{2} & 2\sqrt{2} & 0 & \sqrt{2} & 0 & -5 & 38 & -3 & 0 & -3\sqrt{2} & -3\sqrt{2} & 0 \\
		0 & 0 & 0 & 0 & 0 & 0 & -3 & -3 & 30 & -3\sqrt{2} & 0 & 3\sqrt{2} & 0 \\
		0 & 0 & -3 & 3 & 3 & 12 & 3\sqrt{2} & 0 & -3\sqrt{2} & 36 & -6 & 0 & 3 \\
		0 & 0 & 0 & 0 & 0 & 0 & 3\sqrt{2} & -3\sqrt{2} & 0 & -6 & 36 & -6 & 0 \\
		0 & 0 & -3 & -3 & 3 & 6 & 0 & -3\sqrt{2} & 3\sqrt{2} & 0 & -6 & 36 & 3 \\
		0 & 0 & 0 & 0 & 0 & 0 & 0 & 0 & 0 & 12 & 0 & 12 & 42
	\end{pmatrix}\,.
\end{equation}
\endgroup
The corresponding double trace planar block is
\begin{equation}
	\label{eq:matrix-B}
	B=
	\begin{pmatrix}
		1 & 0 & 2 & 0 & 0 & 0 & 0 & 0 \\
		0 & 2 & 0 & -4 & 0 & 2 & 0 & 0 \\
		1 & 0 & 2 & 0 & 0 & 0 & 0 & 0 \\
		0 & -1 & 0 & 2 & 0 & -1 & 0 & 0 \\
		0 & 0 & 0 & 0 & 1 & 0 & -\sqrt{2} & 0 \\
		0 & 1 & 0 & -2 & 0 & 3 & 0 & -2 \\
		0 & 0 & 0 & 0 & -\sqrt{2} & 0 & 2 & 0 \\
		0 & 0 & 0 & 0 & 0 & -2 & 0 & 2
	\end{pmatrix}\,.
\end{equation}

The trace joining contribution is described by
\begin{equation}
	\label{eq:matrix-C}
	C=\frac{1}{12}
	\begin{pmatrix}
		60 & -4 & 0 & 32 & -4\sqrt{2} & 0 & 0 & 0 \\
		-30 & 2 & 0 & -16 & 2\sqrt{2} & 0 & 0 & 0 \\
		0 & 34 & -60 & 16 & 4\sqrt{2} & 0 & -12 & 0 \\
		-12 & -6 & 12 & -24 & 0 & 0 & -12 & 0 \\
		-12 & -6 & 12 & -24 & 0 & 0 & -12 & 0 \\
		12 & 6 & -12 & 24 & 0 & 0 & 12 & 0 \\
		3\sqrt{2} & -2\sqrt{2} & 0 & -2\sqrt{2} & -31 & -9\sqrt{2} & 9\sqrt{2} & 0 \\
		-3\sqrt{2} & 2\sqrt{2} & 0 & 2\sqrt{2} & 31 & 9\sqrt{2} & -9\sqrt{2} & 0 \\
		0 & 0 & 0 & 0 & 0 & 0 & 0 & 0 \\
		0 & 3 & 18 & 12 & -3\sqrt{2} & -6 & 0 & -6 \\
		0 & -6 & -36 & -24 & 6\sqrt{2} & 12 & 0 & 12 \\
		0 & 3 & 18 & 12 & -3\sqrt{2} & -6 & 0 & -6 \\
		0 & 0 & 0 & 0 & 0 & 0 & 72 & 36
	\end{pmatrix}\,.
\end{equation}
Finally, the trace splitting contribution is given by
\begingroup
\setcounter{MaxMatrixCols}{13}
\setlength{\arraycolsep}{2.5pt}
\begin{equation}
	\label{eq:matrix-E}
	E=\frac{1}{2}
	\begin{pmatrix}
		0 & 0 & 0 & 0 & 2 & 2 & 0 & 0 & 0 & 0 & 0 & 0 & 0 \\
		-2 & 0 & 4 & 0 & -4 & -8 & 0 & 0 & 0 & -4 & 0 & -4 & 0 \\
		1 & 0 & -2 & 0 & -2 & 0 & 0 & 0 & 0 & 0 & -2 & 0 & 0 \\
		2 & 0 & -4 & 0 & -2 & 2 & 0 & 0 & 0 & 2 & -2 & 2 & 0 \\
		0 & 0 & 0 & 0 & 0 & 0 & 0 & 0 & 0 & -2\sqrt{2} & -2\sqrt{2} & -2\sqrt{2} & 0 \\
		0 & 0 & 2 & 0 & -2 & -6 & -2\sqrt{2} & 2\sqrt{2} & 0 & -2 & 0 & -2 & -2 \\
		0 & 0 & -2 & 0 & -4 & 0 & 2\sqrt{2} & -2\sqrt{2} & 0 & 0 & -2 & 0 & 2 \\
		0 & 0 & 0 & 0 & 0 & 0 & 0 & 0 & 0 & 4 & 4 & 4 & 0
	\end{pmatrix}\,.
\end{equation}
\endgroup
Combining these four matrices, the interacting Hamiltonian in the four letter singlet subspace is represented by
\begin{equation}
	H_{\rm int}=
	\begin{pmatrix}
		A & \frac{1}{N}C \\[2pt]
		\frac{1}{N}E & B
	\end{pmatrix}\,.
\end{equation}

\bibliographystyle{JHEP}
\bibliography{qec}

\end{document}